\documentclass[a4paper,11pt]{article}
\usepackage{amsmath,amssymb,amsthm,mathtools}
\usepackage{graphicx}
\usepackage{booktabs}
\usepackage{longtable}
\usepackage{array}
\usepackage{enumitem}
\setlist{itemsep=2pt,topsep=4pt}
\usepackage{xr-hyper}
\IfFileExists{jheppub.sty}{\usepackage{jheppub}}{\usepackage{jhepstandin}}
\usepackage{needspace}
\let\origparagraph\paragraph
\renewcommand{\paragraph}{\needspace{4\baselineskip}\origparagraph}
\numberwithin{equation}{section}
\theoremstyle{plain}
\newtheorem{theorem}{Theorem}[section]

\newtheorem{conjecture}{Conjecture}
\theoremstyle{definition}

\newtheorem{remark}[theorem]{Remark}

\theoremstyle{plain}
\newtheorem{result}{Result}

\newcommand{\dd}{\mathrm{d}}
\newcommand{\ii}{\mathrm{i}}
\newcommand{\ee}{\mathrm{e}}
\newcommand{\Real}{\mathrm{Re}\,}
\newcommand{\Imag}{\mathrm{Im}\,}
\newcommand{\gd}{\mathrm{gd}}
\newcommand{\sech}{\mathrm{sech}}
\newcommand{\epsJ}{\epsilon_{\rm J}}

\makeatletter\gdef\@fpheader{}\makeatother

\title{The Unruh effect beyond uniform acceleration: two competing
origins of the detector response}
\author[a]{Tomohiro Matsuda}
\affiliation[a]{Saitama Institute of Technology, Fusaiji, Fukaya,
Saitama 369-0293, Japan}
\emailAdd{matsuda@sit.ac.jp}

\abstract{Any acceleration that can be realized begins and ends, so no
detector is accelerated uniformly for all time. A detector
accelerated non-uniformly still responds, but it is unclear where the response comes from. The uniform case
hides the answer, because there a single scale, $a/2\pi$, plays three
roles: it sets the decay rate of
the response with the energy gap, it is the temperature assigned to each
instant, and it is the temperature in the Planck factor. The response
then does not show which part comes from the vacuum and which from the
motion. For an Unruh--DeWitt detector coupled to one chiral sector of a
massless field in $1+1$ dimensions, we show that the three roles
separate when the acceleration changes. The decay rate is fixed by the
first obstruction met when the correlation along the worldline is
continued into complex proper time. Two origins compete. For a long burst of acceleration the
obstruction comes from the vacuum, the source of the Unruh temperature.
For a short burst it comes from a singularity of the acceleration, and
the decay rate is unrelated to the Unruh temperature. An exponential tail is
thus not by itself evidence of the Unruh temperature. A temperature
assigned to one instant can be used only below a gap set by how
gradually the acceleration varies. The Boltzmann factor and the rest of
the Planck factor come from two different Stokes phenomena, in time and
in energy, and the second requires acceleration that is uniform for all
time. Uniform acceleration is the one case in which the three roles
coincide; this, not the horizon, is why $a/2\pi$ appears three times.}

\begin{document}
\addtocontents{toc}{\protect\enlargethispage*{3\baselineskip}}
\maketitle
\flushbottom

\section{Introduction}\label{sec:intro}

A detector accelerated uniformly for all time in the Minkowski vacuum
responds as if it were in a thermal bath at the Unruh temperature
$T_{\rm U}=a/2\pi$
\cite{Unruh1976,Fulling1973,Davies1975,CrispinoHiguchiMatsas2008} (we
set $\hbar=c=k_{\rm B}=1$).
The single scale $a/2\pi$ then plays three roles at once. It sets how
fast the response decays with the energy gap of the detector; it is a
temperature that can be assigned to each instant from the acceleration
at that instant; and it is the temperature in the Planck factor and in
detailed balance. Why do the three coincide, and which of them survive
when the acceleration is not uniform? The question is not only one of
principle. Any acceleration that can be realized begins and ends, so
acceleration that is uniform for all time is an idealization. When the
response of a detector shows an exponential tail, one must then ask
whether the tail is evidence of the Unruh temperature. It need not be: a
short burst of acceleration also gives one, with a decay rate unrelated
to $a/2\pi$.

To answer, we separate the elements that enter the response.
Two are inputs: the motion, through the relation between proper time
and the coordinates, and the vacuum, through its two-point function,
which can be continued into a region of complex time.
Together they set how fast the response decays.
One is an approximate description: the osculating hyperbola, the
uniformly accelerated worldline that shares the detector's position,
velocity and acceleration at one instant; followed for all time, it would have a horizon.
One is a property of the result: its thermal form, the Boltzmann
factor, the Planck factor and detailed balance.
For uniform acceleration these elements are locked together, and the
hyperbola coincides with the motion for all time.
When the acceleration changes they come apart, and the three roles of
$a/2\pi$ become three questions. Does the tail come from the vacuum or
from the motion? How far can a description made at one instant be
trusted? Where does the Planck factor come from, if not from a horizon?

We find that the two inputs compete: both limit the response once the
correlation is
continued into complex time, and the decay rate is set by whichever
limit is met first: the vacuum gives the tail familiar from the Unruh
effect, the motion a tail set by how abruptly the acceleration changes.
A description made at one instant reproduces the response only below a
gap, which grows as the acceleration varies more gradually.
The Planck factor needs acceleration that is uniform for all times.
Uniform acceleration is the one case in which the motion coincides with
its osculating hyperbola for all time, supplies no singularity, and
gives a correlation that is periodic in imaginary time; this is why the
Unruh temperature there is both local and exact.
In flat spacetime the state is the Minkowski vacuum throughout, so the
motion can be isolated cleanly; we do this here.
Section~\ref{sec:open} applies the same separation briefly to a detector
at rest outside a cold star.
How far a description made at one instant
can be trusted is examined in Sec.~\ref{sec:slow}, and where the Planck
factor comes from in Sec.~\ref{app:stokes}.

To separate the elements we need a statement of the Unruh effect that
stays defined when the acceleration changes.
We use the Unruh--DeWitt detector. 
To lowest order in the coupling its response
depends on the field only through the two-point function evaluated on
the worldline.
It sees the motion only through the worldline and the
state only through the two-point function, which allows us to keep these
two elements apart. 
Below we compare the detector with other statements of the Unruh
effect.

\paragraph{Four statements called ``Unruh effect''.}
\phantomsection\label{par:fourstatements}
Earman compared the particle, modular and detector
approaches and argued that ``the Unruh effect'' is best read as a family
of related but distinct effects \cite{Earman2011}.
We add the flux version and ask which of them remains defined when the
acceleration changes: 
\begin{description}[itemsep=1pt]
\item[(A) Bogoliubov.] The Minkowski vacuum has thermal occupation
  numbers at temperature $a/2\pi$ in Rindler modes \cite{Unruh1976},
  the modes that oscillate in the proper time of an observer accelerated
  uniformly for all time. This is a statement about the field. In a stronger
  form, the whole state of the field restricted to one wedge is thermal,
  through its entanglement with the other wedge across the horizon; we
  return to this in Sec.~\ref{app:stokes}. Both forms assume eternal
  uniform acceleration.
\item[(A$'$) Flux.] This is a statement about the radiated field, not
  about a detector. A moving mirror in $1+1$ dimensions radiates a
  thermal flux when it relates the incoming and outgoing null
  coordinates exponentially \cite{FullingDavies1976}, and can radiate a
  nearly Planckian one at an instantaneous temperature
  \cite{BarceloEtAl2011}.
\item[(B) Detector.] An Unruh--DeWitt detector on a uniformly
  accelerated worldline satisfies detailed balance at temperature
  $a/2\pi$ \cite{Unruh1976,CrispinoHiguchiMatsas2008}. Its response
  depends only on the two-point function pulled back to the worldline.
\item[(C) Algebraic.] The vacuum restricted to a wedge algebra is a
  Kubo--Martin--Schwinger (KMS) state at temperature $a/2\pi$ with
  respect to the proper time of an observer accelerated uniformly in the
  wedge \cite{BisognanoWichmann1975,BisognanoWichmann1976}.
\end{description}
All four agree for uniform acceleration, but
when the acceleration changes they part. 
(A) requires a choice of global modes \cite{DoriaMunoz2015}.
(C) needs a wedge, which no longer exists. (A$'$) remains defined but
describes the emitted flux, not the observer. 
Only (B) refers directly to the actual worldline; it is the statement we
use to separate the elements.
The osculating hyperbola matches the motion at one instant and is only
an approximation away from it, so we do not write the whole worldline in
its frame.
Analyticity is used to continue the actual worldline into complex time,
not to extend the hyperbola.

The response is the excitation probability $F(E)$ of a detector with gap
$E$, coupled through a proper-time derivative to one chiral sector of a
massless field in $1+1$ dimensions; planar motion in $3+1$ dimensions is
discussed in Sec.~\ref{sec:31}. The proper acceleration $a(\tau)$ is
assumed to be real-analytic, and the motion asymptotically inertial. The
model is set up in Sec.~\ref{sec:concepts}, and symbols used in more
than one section are listed in Appendix~\ref{app:notation}.

\begin{figure}[t]
\centering
\includegraphics[width=\textwidth]{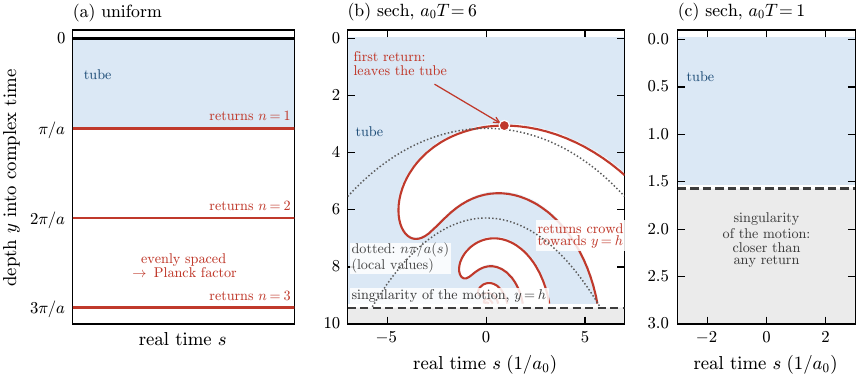}
\caption{The hidden singularities in complex time: real time
$s=\Real\tau$ across, depth $y=-\Imag\tau$ downward ($a_0=1$). Red:
returns. Blue: $\Delta v$ is inside the tube of the vacuum
(Sec.~\ref{par:state}). Dashed: the depth $h$ of the nearest singularity
of the acceleration; grey: beyond it. The singularity closest to real
time fixes the decay rate $d$ of Eq.~\eqref{eq:intro_d}. (a)~Uniform
acceleration: returns at $y=n\pi/a$. (b)~$a=a_0\sech(\tau/T)$, $a_0T=6$:
the first return (red point, depth $y_{\rm tube}$) is closest; dotted,
the local values $n\pi/a(s)$. (c)~$a_0T=1$: the singularity of the
acceleration is closest.}
\label{fig:returns}
\end{figure}

\paragraph{Singularities in complex time.}
\phantomsection\label{par:returns}
The response of the detector rests on a single function: the correlation
of the field between two points of the worldline. 
The motion says where the two points are.
The state of the field, here the Minkowski vacuum,
says how the field is correlated between them. 
Each gives its own kind of singularity, hidden at real times 
but visible in complex time. 
Figure~\ref{fig:returns} is a map of the hidden singularities, with real
time across and the depth into complex time downward.
The first kind comes from the motion (dashed): the more abruptly the
acceleration changes, the closer it lies to real time.
 The second comes from the vacuum (red). The correlation depends on the
 two points only through the difference $\Delta v=v-v'$ of their null
 coordinate $v=t+x$: the motion turns the two times into $\Delta v$, and
 the vacuum turns $\Delta v$ into the correlation.
 The correlation~\eqref{eq:ksum} is a sum over $k$ of waves $\ee^{-\ii
 k\Delta v}$ with only $k>0$, because the vacuum is the state of lowest
 energy. 
Each wave is smooth, but the sum over $k$ can be singular, just as in
$1-t^2+t^4-\cdots=1/(1+t^2)$ every term is smooth and yet the sum is
singular at $t=\pm\ii$.
When $\Delta v$ has a negative imaginary part,
every wave is damped, and the sum converges. 
This half-plane is the \emph{tube}, the same for every motion. 
Moved from one real time into
complex time, in opposite directions, the two points start at
$\Delta v=0$ and enter the tube (blue); at some depth $\Delta v$ comes
back to zero, where no wave is damped and the sum diverges.
 We call this a \emph{return} (Sec.~\ref{par:state}).

The singularity closest to real time matters most; we call it the
first obstruction.
The two points are
moved in opposite directions, so at depth $y$ they are separated by
$2y$, and the decay of the response displays the ``temperature''
$1/(2y)$ (Sec.~\ref{sec:theorem}). 
The closer the singularity, the higher this temperature.

\begin{figure}[t]
\centering
\includegraphics[width=\textwidth]{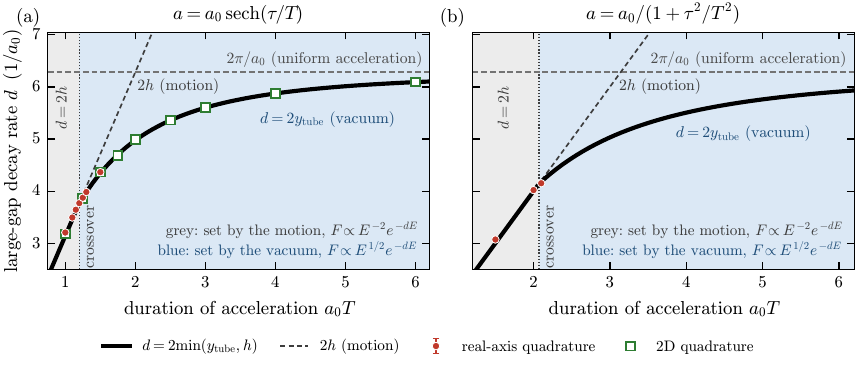}
\caption{The tube-exit rule~\eqref{eq:rule} at a glance: the decay rate
$d$ of the intrinsic response against the duration $a_0T$, for
(a)~$a=a_0\sech(\tau/T)$ and (b)~$a=a_0/(1+\tau^2/T^2)$ ($a_0=1$). For
long acceleration $d=2y_{\rm tube}$ is set by the vacuum (blue) and
approaches $2\pi/a_0$; for short bursts $d=2h$ is set by the
singularity of the acceleration (grey). Control passes from one to the
other at the vacuum--motion crossover (dotted; dashed: continuation of $2h$). Red points and
open squares: independent numerical evaluations, the red ones without
analytic continuation or asymptotics (Sec.~\ref{sec:verification}).}
\label{fig:summary}
\end{figure}

For uniform acceleration (a) the motion has no singularity, and the
returns are evenly spaced: the first, at depth $\pi/a$, gives the Unruh
temperature $a/2\pi$, and the regularity gives the Planck factor
(Sec.~\ref{sec:model}). 
When the acceleration changes slowly (b), the vacuum singularity is still
the closer of the two, but the returns are no longer evenly spaced.
When it changes rapidly (c), the motion singularity is closer. 
What this does to the response is shown in Fig.~\ref{fig:summary}.
Reading it does not require extreme gaps: for a long burst the
asymptotic form is accurate to a few per cent already at $E=4a_0$
(Sec.~\ref{sec:verification}).

\paragraph{The local frame and its range.}
A local description of the Unruh effect freezes the acceleration at one
instant and uses the rest frame of the osculating hyperbola
\cite{Matsuda2024moving,Matsuda2025qft}. When the acceleration changes,
this frame departs from the actual motion, the more so the longer the
time elapsed, while the thermal form needs correlations over long
times. For uniform acceleration the frozen frame is exact at all times: the
worldline is then the orbit of a boost, which leaves the vacuum
unchanged, so the correlation does not depend on the instant
(Sec.~\ref{sec:model}). This is why the standard calculation is
legitimate and its result thermal. Otherwise the frame has a limited range, and this sets up to
what gap a local temperature can be used (Secs.~\ref{par:range}
and~\ref{sec:slow}). The actual worldline has no such range; what it
limits is the response itself, through its continuation to complex
time.

\paragraph{Stokes phenomena.}
A third view follows the excitation amplitude itself rather than the
singularities of the correlation. An exponentially small amplitude does
not grow gradually: it switches on across a Stokes line, as in a
Landau--Zener transition. Such Stokes phenomena occur in time and in
energy. For uniform acceleration the two give different parts of the
Planck factor; for a burst only the one in time remains, with Stokes
lines from both the vacuum and the motion (Sec.~\ref{app:stokes}).

\paragraph{Which view answers which question.}
The tail is fixed by the obstruction met first, so the singularities in
complex time tell whether the tail comes from the vacuum or from the
motion. A description made at one instant is
supplied by the local frame, and the singularities give the exact
response to test it against. For uniform acceleration the regularity
of the returns gives the Planck factor, but not where its parts come
from; Stokes phenomena show that the Boltzmann factor and the rest come
from different sources.

\paragraph{Our main results.}
\begin{enumerate}[label=(\roman*)]
\item \emph{Where the tail comes from: the tube-exit rule}
      (Result~\ref{thm:rule}).
      In a burst the acceleration dies out in the far past and future,
      so the detector can be coupled at all times and its excitation
      probability, the intrinsic response $F^\infty(E)$, is finite
      (Sec.~\ref{sec:intrinsic}); it is a total probability, not a rate
      (Sec.~\ref{sec:equation_state}).
      Under the conditions of Result~\ref{thm:rule} it decays as
      $E^n\ee^{-dE}$, and in general its decay rate is at least $d$, with
\begin{equation}\label{eq:intro_d}
d=2\min\big(y_{\rm tube},\,h\big).
\end{equation}
      Here $y_{\rm tube}$ is the depth of the shallowest return, where
      $\Delta v$ leaves the tube (red point in Fig.~\ref{fig:returns}(b);
      Sec.~\ref{def:tubeexit}), and $h$ that of the nearest singularity of
      the acceleration. A long burst meets the return first and gives the
      tail familiar from the Unruh effect; a short one meets the
      singularity, and $d=2h$ bears no relation to $a/2\pi$. No extreme
      burst is needed for the change: for the $\sech$ profile it occurs at
      $a_0T\approx1.2$, a maximal Lorentz factor of about $3.4$ relative to
      the rest frame at the peak (Sec.~\ref{sec:testprofiles},
      Fig.~\ref{fig:summary}). The response itself shows which obstruction
      is met: $n=\tfrac12$ at a return, and $n=-2$ at a simple pole of the
      acceleration, a form reached only at much larger gaps
      (Result~\ref{thm:singsharp}). For planar motion in
      $3+1$ dimensions the bound is derived and $n$ is conjectured
      (Sec.~\ref{sec:31}).
\item \emph{How far a description made at one instant can be trusted}
      (Results~\ref{prop:uniformlimit} and~\ref{res:chiral}).
      The frozen-acceleration approximation assigns to each instant the
      temperature $a/2\pi$ of its acceleration and adds up the responses.
      At first order in the dimensionless jerk $\epsJ=\dot a/a^2$ the two
      chiral sectors depart from it in opposite directions, with
      temperatures $(a\mp\dot a/a)/2\pi$; the difference cancels for a
      detector coupled to both alike (Sec.~\ref{sec:firstorder}). This
      refines earlier adiabatic expansions
      \cite{KothawalaPadmanabhan2010,BarbadoVisser2012}.
      Beyond first order the approximation fails at large gap. Even for a
      long burst the first return lies closer to real time than the
      approximation assumes, by only about $3\%$ of its depth, but the
      effect grows exponentially with the gap: the actual response exceeds
      the approximation by $\ee^{E/E_{\rm ad}}$, with
\begin{equation}\label{eq:intro_Ead}
E_{\rm ad}\approx0.14\,\frac{a_0^4}{|\ddot a(0)|},
\end{equation}
      where $a_0$ and $\ddot a(0)$ are the acceleration and its second
      derivative at the peak. A local temperature therefore holds for
      $E\ll E_{\rm ad}$ and fails beyond (Sec.~\ref{sec:uniformlimit}).
      This is not a matter of extreme gaps: already at $E=2$--$3\,a_0$ a
      long burst excites the detector 40 to 70 per cent more than the
      approximation predicts (Sec.~\ref{sec:relevance}).
\item \emph{Where the Planck factor comes from}
      (Sec.~\ref{app:stokes}).
      For uniform acceleration the amplitude switches on across a Stokes
      line in time, in the same way at any instant \cite{Matsuda2025qft};
      this gives the Boltzmann factor. As the Landau--Zener picture needs
      a gap, it belongs to the detector, statement~(B). The rest of the
      Planck factor comes from a second Stokes phenomenon, in energy, that
      of $\Gamma(1-\ii E/a)$ \cite{Berry1991gamma,LearEtAl2026}; a similar
      one appears in the Bogoliubov coefficients of statement~(A). It
      needs acceleration that is uniform for all times. For a burst only
      the Stokes phenomenon in time remains, and it gives the tail of
      item~(i), which displays a ``temperature'' but not the temperature
      of a state. There the
      vacuum and the motion compete through two Stokes lines already for a
      single momentum $k$ of the emitted quantum; the kink of
      Fig.~\ref{fig:summary} appears only in the sum over $k$
      (Sec.~\ref{sec:stokes_crossover}).
\end{enumerate}

\paragraph{Earlier views.}\phantomsection\label{sec:related}The question of which part comes from
the motion and which from the vacuum is not new, but it has been
answered in one direction at a time, and for different ones of the
four statements. Hu and Raval--Hu--Koks attribute the near-thermal
radiance of detectors, mirrors and collapsing bodies to the exponential
red-shift between the observer's and the inertial null coordinates
\cite{Hu1996,RavalHuKoks1997}. Buchholz, Solveen and Verch argue that
the vacuum is not thermal for an accelerated observer: its empirical
temperature vanishes, $a/2\pi$ only indicates the acceleration, and a
probe's response comes from its coupling to the vacuum rather than from
a heat bath \cite{BuchholzSolveen2013,BuchholzVerch2015,BuchholzVerch2016}.
Srinivasan and Padmanabhan obtain the thermal factor for field modes
from a complex path around a horizon pole \cite{SrinivasanPadmanabhan1999}.
Our statements concern the detector, statement~(B), and are consistent
with the second view: we determine the decay of a response, not a
temperature of the state. In the detector response the two inputs are
present at once and are not alternatives: the exponential red-shift enters
through the returns, which depend on the trajectory and on the
state, the motion enters separately through the singularities of the
acceleration, and the decay rate is set by whichever is closest to real
time.

\paragraph{Related work.}\phantomsection\label{sec:literature}
\begin{itemize}
\item \emph{Slowly changing acceleration:} adiabatic expansions of the
detector response \cite{KothawalaPadmanabhan2010,BarbadoVisser2012};
a time-varying ``temperature'' that follows the acceleration
\cite{OstapchukEtAl2012}.
\item \emph{Transition rates and switching:} smooth acceleration from
rest \cite{Schlicht2004}; regulator-free rates
\cite{LoukoSatz2006,Satz2007,HodgkinsonLouko2012}; finite windows
\cite{SriramkumarPadmanabhan1996,FewsterJuarezAubryLouko2016};
power-law tails \cite{ObadiaMilgrom2007,BarbadoVisser2012}.
\item \emph{Particular motions:} acceleration of finite duration
\cite{DubeyKolekar2026}; special trajectories
\cite{AhmadzadeganKempf2017,Sobrero2025,RodriguezEtAl2025}; oscillatory
motion \cite{DoukasLinHuMann2013}; circular and other stationary motion,
where the effective temperature also depends on the gap
\cite{BiermannEtAl2020,ParryLouko2025,GoodEtAl2020}.
\item \emph{Mirrors and horizons:} mirrors and $1+1$ black holes
\cite{JuarezAubryLouko2014}; thermal responses without horizons
\cite{RovelliSmerlak2012,Nicolaevici2015}.
\item \emph{Local temperature:} from the radiated flux,
statement~(A$'$) \cite{BarceloEtAl2011,BarceloEtAl2011b}; from relative
entropy, statement~(C)
\cite{AriasBlancoCasiniHuerta2017,AriasCasiniHuertaPontello2017,CaminitiEtAl2025}.
\end{itemize}
Most of these works follow the response in time or expand it about
uniform acceleration. Here we ask instead which obstruction in complex
time fixes its decay.

The idea that an exponentially small transition probability is fixed by
a point in complex time is old: it governs non-adiabatic transitions in
quantum mechanics
\cite{Dykhne1962,DavisPechukas1976,HwangPechukas1977,Berry1990,JoyeKunzPfister1991,HagedornJoye2004}
and particle production by external fields
\cite{DumluDunne2010,DumluDunne2011,SemrenTorgrimsson2025}.

Section~\ref{sec:concepts} sets up the kinematics of the worldline,
the detector model and the two inputs, motion and vacuum.
Section~\ref{sec:theorem} contains the tube-exit rule, the test profiles
and the vacuum--motion crossover, the singularity regime and planar motion in $3+1$
dimensions;
Sec.~\ref{sec:slow} long and slowly varying acceleration;
Sec.~\ref{app:stokes} Stokes phenomena of the detector amplitude;
Sec.~\ref{sec:discussion} summarizes what we learned.
A window is needed to define a rate, for uniform acceleration or at each
instant of a non-uniform motion, but not for a burst; Appendix~\ref{app:windows} describes what
it adds when it is used.

\section{The model}\label{sec:concepts}

This section sets up the model: the worldline, which describes the
motion (Sec.~\ref{sec:worldlines}); the osculating hyperbola, which
gives the approximate description (Sec.~\ref{sec:osculating}); and the
detector, which gives the response (Sec.~\ref{sec:model}).
Section~\ref{sec:equation_state} then describes what changes when the
acceleration varies, and the two inputs, the motion and the state of the
field.

\subsection{Worldlines in $1+1$ dimensions}\label{sec:worldlines}\label{sec:kinematics}

We work in $1+1$ dimensional Minkowski space with $\dd s^2=-\dd
t^2+\dd x^2$.
A timelike worldline in proper time $\tau$ is described by its
rapidity\footnote{The rapidity $\eta$ is the hyperbolic angle of
the four-velocity, and the velocity is $\tanh\eta$. A boost along $x$
shifts $\eta$ by a constant, so the acceleration $\dot\eta$ below does
not depend on the frame.}
$\eta(\tau)$:
\begin{equation}\label{eq:traj}
\dot t=\cosh\eta,\qquad \dot x=\sinh\eta,
\end{equation}
where the dot denotes the derivative with respect to $\tau$.
The four-velocity is $U=(\cosh\eta, \sinh\eta)$ and $\dot U=\dot\eta\,N$
with $N\equiv(\sinh\eta,\cosh\eta)$, a unit spacelike vector orthogonal
to $U$. 
Hence the proper acceleration is
\begin{equation}
a(\tau)=\dot\eta(\tau).
\end{equation}
With light-cone coordinates $v=t+x$, $u=t-x$, Eq.~\eqref{eq:traj} becomes
\begin{equation}\label{eq:vu}
\dot v=\ee^{\eta},\qquad \dot u=\ee^{-\eta}.
\end{equation}
For uniform acceleration $\eta=a\tau$, after choosing constants we have
\begin{equation}\label{eq:uniform}
v(\tau)=\frac{\ee^{a\tau}}{a},\qquad u(\tau)=-\frac{\ee^{-a\tau}}{a},
 \qquad uv=-\frac1{a^2}. 
\end{equation}
If $a(\tau)$ is real-analytic, $\eta$, $v$ and $u$ continue to
holomorphic functions in a neighbourhood of the real axis; continued
further, they may be multivalued.
Since $v$ is real on the real axis, we have
$v(\bar\tau)=\overline{v(\tau)}$.
The singularities of $\eta$ and the returns of $v$ met in this
continuation set the decay of the response
(Sec.~\ref{sec:theorem}).

\subsection{The osculating hyperbola and the dimensionless jerk}
\label{sec:osculating}

The local description replaces the worldline near each instant $\tau_0$
by the uniformly accelerated worldline that agrees with it there in
position, velocity and acceleration. For $a(\tau_0)\neq0$ this worldline
is unique and is a hyperbola, the \emph{osculating hyperbola} at
$\tau_0$: the worldline with the acceleration frozen at $a(\tau_0)$.
Like every uniformly accelerated worldline, it stays at proper distance
$1/a(\tau_0)$ from a fixed point, its centre
\begin{equation}\label{eq:b}
b(\tau_0)=X(\tau_0)-\frac{N(\tau_0)}{a(\tau_0)} .
\end{equation}
If the acceleration kept the value $a(\tau_0)$ for ever, the observer
would have Rindler horizons $v=v_b(\tau_0)$ and $u=u_b(\tau_0)$, which
cross at $b$; we call $b$ the \emph{crossing point}.
(For Killing horizons this point is called the
bifurcation point~\cite{KayWald1991}.)
 For \eqref{eq:uniform}, we have $b=0$.

We use $b$ for three reasons.
First, the horizons that the local description assigns to the observer
at $\tau_0$ are those of the osculating hyperbola, and they cross at
$b(\tau_0)$; as $\tau_0$ varies, $b$ follows them.
Second, its velocity, Eq.~\eqref{eq:bdot}, gives the
dimensionless jerk a direct meaning: the speed at which the
crossing point moves.
Third, the rates measured from the moving
horizons, Eq.~\eqref{eq:kappa}, differ from $a$ at first order in
$\epsJ$, which is the chiral splitting of Sec.~\ref{sec:firstorder}.
The point $b$ belongs to the local description only; the tube-exit rule
of Sec.~\ref{sec:theorem} does not use it.

\paragraph{Velocity of the crossing point.}
\phantomsection\label{lem:bdot}
The crossing point moves with the velocity
\begin{equation}\label{eq:bdot}
\frac{\dd b}{\dd\tau}=\frac{\dot a}{a^2}\,N ,
\end{equation}
where we have used $\dot X=U$ and $\dot
N=\dot\eta(\cosh\eta,\sinh\eta)=aU$, which give
$\frac{\dd}{\dd\tau}\big(\frac{N}{a}\big)=\frac{\dot N}{a}-\frac{\dot
a}{a^2}N=U-\frac{\dot a}{a^2}N$, and $\dot b=U-\big(U-\frac{\dot
a}{a^2}N\big)=\frac{\dot a}{a^2}N$. 

\paragraph{Dimensionless jerk.}
The jerk is $\dot a$. 
The dimensionless combination
\begin{equation}\label{eq:epsJ}
\epsJ\equiv\frac{\dot a}{a^2}
\end{equation}
measures the departure from uniform acceleration. 
Its plainest meaning
is the fractional change of the acceleration during one acceleration
time: $\Delta a/a\simeq\epsJ$ for $\Delta\tau=1/a$.
Equation~\eqref{eq:bdot} gives it a geometric meaning: $\epsJ$
is the velocity, in units of $c$, with which the crossing point
moves in the direction $N$.
It is the small
parameter of the near-uniform analyses: Raval, Hu and Koks introduce it
as the measure of departure from uniform acceleration
\cite{RavalHuKoks1997}, Kothawala and Padmanabhan assume it small
\cite{KothawalaPadmanabhan2010}, and Barbado and Visser expand in it and
in the higher ratios $a^{(l)}/a^{l+1}$ \cite{BarbadoVisser2012}.
At an extremum of $a$, $\epsJ=0$, and
the leading measure is the second-order ratio
\begin{equation}\label{eq:eps2}
\epsilon_2\equiv\frac{|\ddot a|}{a^3}.
\end{equation}
Both measure how far the osculating hyperbola can be trusted in units of
the acceleration time: over a separation $\Delta$, its rapidity differs
from the actual one by $\tfrac12\dot a\,\Delta^2$, which is
$2\pi^2\epsJ$ at the separation $\Delta=2\pi/a$ of the thermal poles,
or by $\tfrac16|\ddot a|\Delta^3$, which is $\tfrac43\pi^3\epsilon_2$
there.

\paragraph{Chiral rates.}\phantomsection\label{cor:kappa}
The local description predicts a temperature for each chiral sector
separately, and the two predictions differ when the acceleration
changes.
For uniform acceleration the null coordinates measured from the
horizons grow and shrink exponentially in proper time,
$v-v_b=\ee^{a\tau}/a$ and $u_b-u=\ee^{-a\tau}/a$. 
The horizons serve here only to fix the origin of the null coordinates;
the response contains $v$ only through 
$\Delta v$ and $\dot v$.
In the Minkowski vacuum the rate $a$ corresponds to the temperature
$a/2\pi$ (Sec.~\ref{sec:model}).
For a general trajectory the local description measures these rates
from the horizons of the osculating hyperbola; we call them the chiral
rates:
\begin{equation}\label{eq:kappa}
\kappa_v\equiv\frac{\dd}{\dd\tau}\ln\big(v-v_b\big)=a-\frac{\dot a}{a}=a(1-\epsJ),\qquad
\kappa_u\equiv-\frac{\dd}{\dd\tau}\ln\big(u_b-u\big)=a+\frac{\dot a}{a}=a(1+\epsJ),
\end{equation}
where the sign of $\kappa_u$ is chosen so that both equal $a$ for uniform
acceleration. 
To derive \eqref{eq:kappa}, note that in light-cone
components $N_v=N_t+N_x=\ee^{\eta}$ and $N_u=N_t-N_x=-\ee^{-\eta}$, so
\eqref{eq:b} gives $v-v_b=\ee^{\eta}/a$ and $u_b-u=\ee^{-\eta}/a$. 
By
\eqref{eq:vu} and \eqref{eq:bdot},
\[
\frac{\dd}{\dd\tau}(v-v_b)=\ee^{\eta}\big(1-\epsJ\big),\qquad
\frac{\dd}{\dd\tau}(u_b-u)=-\ee^{-\eta}\big(1+\epsJ\big),
\]
and dividing by $v-v_b$ and $u_b-u$ gives \eqref{eq:kappa}.
For a changing acceleration this origin moves with the crossing point,
and this gives the terms $\mp\dot a/a$. 

To first order in $\epsJ$ the two chiral sectors respond
approximately as at uniform acceleration $\kappa_{v,u}$, i.e.\
approximately Planckian at $\kappa_{v,u}/2\pi$ for moderate gaps
(Sec.~\ref{sec:firstorder}).

\subsection{The detector model}\label{sec:model}

An Unruh--DeWitt detector is a two-level system with energy gap $E$ that
moves along the worldline and is coupled to the field there. For $E>0$
it starts in its lower state and $F(E)$ describes its excitation; $E<0$
describes the reverse transition.
We use a massless scalar in $1+1$ dimensions,
 $\phi=\phi_R(u)+\phi_L(v)$.
 To avoid the infrared problem of the massless field in two dimensions
 we couple the detector to the proper-time derivative of the field
 (derivative coupling \cite{JuarezAubryThesis}). 
The two chiral sectors then decouple.
We use one sector. A detector coupled to one sector sees the first
correction to the local temperature, of first order in the jerk,
because each sector has its own chiral rate, Eq.~\eqref{eq:kappa}; for
a non-chiral coupling the corrections of the two sectors cancel at
first order (Sec.~\ref{sec:firstorder}). 
For the left-moving sector we have
\begin{equation}\label{eq:ksum}
\langle0|\partial_v\phi_L(v)\,\partial_{v'}
 \phi_L(v')|0\rangle=\frac{1}{4\pi}\int_0^\infty k\,\ee^{-\ii k(v-v'-\ii0)}\,\dd k
 =-\frac{1}{4\pi}\frac{1}{(v-v'-\ii0)^2},
\end{equation}
and by using the chain rule $\frac{\dd}{\dd\tau}\phi_L(v(\tau))=\dot
v\,\partial_v\phi_L$, the pulled-back two-point function is
\begin{equation}\label{eq:Wv}
W_v(\tau,\tau')=-\frac{1}{4\pi}\,\frac{\dot v(\tau)\,\dot
 v(\tau')}{\big(v(\tau)-v(\tau')-\ii0\big)^2}. 
\end{equation}
The $-\ii0$ in Eq.~\eqref{eq:Wv} marks the side on which the sum over
$k$ in Eq.~\eqref{eq:ksum} converges: since $k>0$, every wave
$\ee^{-\ii k(v-v')}$ is damped when $\Imag(v-v')<0$. This half-plane is
the \emph{tube}. It is set by the state alone and is the same for every
motion, while the motion, through $v(\tau)$, decides where complex
$\tau$ and $\tau'$ take $v-v'$ out of it (Sec.~\ref{par:state}).
$W_u$ is the same with $v\to u$.
To lowest order in the coupling, the transition probability with gap $E$
and switching function $\chi$ (see below) is proportional to 
\begin{equation}\label{eq:F}
F(E)=\int\!\!\int\dd\tau\,\dd\tau'\,\chi(\tau)\chi(\tau')\, \ee^{-\ii
 E(\tau-\tau')}\,W(\tau,\tau').
\end{equation}
In $W$ the sum over $k$ of Eq.~\eqref{eq:ksum} has been done first. Doing
it last instead gives
\begin{equation}\label{eq:Brep}
F(E)=\frac{1}{4\pi}\int_0^\infty k\,|B(E,k)|^2\,\dd k,\qquad
B(E,k)=\int_{\mathbb R}\chi(\tau)\,\ee^{\eta(\tau)}\,
\ee^{-\ii(E\tau+kv(\tau))}\,\dd\tau,
\end{equation}
where $B$ is the amplitude for the detector to be excited while a
quantum of momentum $k$ is created \cite{UnruhWald1984}.

\paragraph{Switching functions (window).}\phantomsection\label{par:windows}
The switching function $\chi(\tau)$ describes how the coupling is turned
on and off; we also call it the \emph{window}. When the acceleration
never ends, as for uniform acceleration, the transition probability
grows with the time of coupling, and a window defines a rate
\cite{Unruh1976}; a rate at each instant of a non-uniform motion is
defined by switching the detector off at that instant
\cite{Schlicht2004,LoukoSatz2006,ObadiaMilgrom2007,BarbadoVisser2012}.
A burst of acceleration needs no window. Since the acceleration ends, a
detector can be coupled at all times, $\chi\equiv1$, and its transition
probability is finite; for the derivative coupling no regulator is
needed \cite{JuarezAubryLouko2014}. We call it the \emph{intrinsic
response} $F^\infty$ (Sec.~\ref{sec:intrinsic}). It is a total
probability, not a rate, and equals the limit of $F$ as a smooth window
of any shape is stretched. Below, windows therefore appear only for
uniform acceleration and as a device in the derivations and the numerics;
what they add when used anyway is described in
Appendix~\ref{app:windows}.

\paragraph{Uniform acceleration.} For proper acceleration $a$,
Eq.~\eqref{eq:uniform} gives
$v-v'=\frac2a\ee^{a(\tau+\tau')/2}\sinh\frac{a(\tau-\tau')}{2}$ and
$\dot v\dot v'=\ee^{a(\tau+\tau')}$, which give
\begin{equation}\label{eq:Wuniform}
W_v=-\frac{a^2}{16\pi}\,\frac{1}{\sinh^2\!\big(a(\Delta-\ii0)/2\big)},
 \qquad\Delta=\tau-\tau'.
\end{equation}
It depends only on $\Delta$, and is periodic under
$\Delta\mapsto\Delta+2\pi\ii/a$.
Also, it has double poles at $\Delta=2\pi\ii n/a$, $n\in\mathbb Z$.
For $E>0$ and a long switching time the contour is closed in the lower
half-plane; the pole at $\Delta=-2\pi\ii n/a$ ($n\ge1$) contributes
$\ee^{-2\pi nE/a}$, and summing them gives the
Planck factor and detailed balance $F(E)/F(-E)=\ee^{-2\pi E/a}$. 
To be more explicit, the Fourier transform of \eqref{eq:Wuniform} is 
\begin{equation}\label{eq:Ghat}
\hat W_v(E)=\int\dd\Delta\, \ee^{-\ii
 E\Delta}W_v(\Delta)=\frac{E/2}{\ee^{2\pi E/a}-1}, 
\end{equation}
valid for both signs of $E$. For a window (the duration of the coupling)
of length $L\gg1/a$ the response is
\begin{equation}\label{eq:Funiform}
F(E)\simeq L\,\frac{E/2}{\ee^{2\pi E/a}-1}
\;\longrightarrow\;L\,\frac E2\,\ee^{-2\pi E/a}\quad(E\gg a).
\end{equation}
In Fig.~\ref{fig:returns}(a) the poles are the returns, at depth
$y=n\pi/a$ with $\Delta=-2\ii y$. Since $W_v$ repeats after each period,
every step past a return adds the same term multiplied by
$\ee^{-2\pi E/a}$. This repetition is the Kubo--Martin--Schwinger
condition. The first return alone fixes only the tail; the repetition
gives detailed balance at every gap, and only then is $a/2\pi$ a
temperature that the detector reads from the ratio of excitation to
de-excitation.

\paragraph{Why the uniform calculation is legitimate.} The uniform
calculation looks local: it uses only the acceleration $a$, and the
frozen-acceleration approximation applies it at each instant with
$a\to a(\tau)$. It is legitimate for a reason that is not a property of
one instant. The detector refers the vacuum to its instantaneous rest
frames $\Lambda(\tau)$, with
$\dot\Lambda=\Lambda\,a(\tau)K$, where $K$ is the boost generator.
Freezing $a$ at $\tau_0$ gives the osculating frames
$\Lambda(\tau_0)\exp\big((\tau-\tau_0)\,a(\tau_0)K\big)$
(Sec.~\ref{sec:osculating}), which in general agree with the actual
frames only near $\tau_0$ (Sec.~\ref{par:range}). For uniform
acceleration they agree everywhere, because $\eta$ is linear and
$\Lambda(\tau_0)^{-1}\Lambda(\tau)$ depends only on $\tau-\tau_0$; the
latter is stationarity. The data at one instant are then complete, and
integrating \eqref{eq:Wuniform} over all real $\Delta$ is legitimate. This
is exactly what a varying acceleration removes.

\subsection{Non-uniform acceleration: what changes, and the two inputs}\label{sec:equation_state}

For a non-uniform profile the uniform calculation of
Sec.~\ref{sec:model} changes in three ways, listed below. Instead of the
sum over poles, the decay is then fixed by the tube-exit rule,
whose two inputs, the motion and the state of the field,
are described in the rest of this section.
(i)~\emph{No constant rate.} In midpoint and separation variables,
$s=(\tau+\tau')/2$ and $\Delta=\tau-\tau'$, the motion is not
stationary, so $W_v(s,\Delta)$ depends on $s$ and not only on $\Delta$.
For a burst we use the intrinsic response $F^\infty$ instead
(Sec.~\ref{par:windows}). 
(ii)~\emph{A dominant time.} 
The depth at which a shifted point leaves
the tube depends on $s$, so the large-gap response depends mainly on the
coupling near the real time $s_*$ where this depth is smallest
(Sec.~\ref{def:tubeexit}). We call $s_*$ a dominant time.
(iii)~\emph{No exact detailed balance.} For non-uniform
acceleration $W_v$ is not periodic in imaginary $\Delta$, so the
repetition that gives detailed balance in Sec.~\ref{sec:model} is lost.
The first obstruction still sets the tail (Sec.~\ref{sec:theorem}), but
the deeper returns are no longer copies of the first. Thus the inverse
$1/d$ of the decay rate is a ``temperature'' that the tail
displays, not the temperature of a state.

\paragraph{The motion: real-analytic acceleration.} We assume that
$a(\tau)$ is real-analytic. The trajectory then continues into the strip
$|\Imag\tau|<h$, bounded by the nearest complex singularity of $a$
(dashed in Fig.~\ref{fig:returns}). The depth $h$ is also the time scale
on which the acceleration changes: its frequency spectrum decays like
$\ee^{-h|\omega|}$ \cite{PaleyWiener1934,ReedSimonII}, so the more
abrupt the change, the smaller $h$. Acceleration that switches off
exactly is not real-analytic and lies outside the tube-exit rule.

\paragraph{The state: the vacuum and its tube.}\phantomsection\label{par:state}
The vacuum guarantees analyticity in the tube $\Imag(v-v')<0$ of
Sec.~\ref{sec:model} \cite{StreaterWightman}. To enter it, $\tau$ moves
down and $\tau'$ up. Take $\tau=s-\ii y$ and its mirror image
$\tau'=s+\ii y$, for which $v(\tau')=\overline{v(\tau)}$. Where
$v(\tau)$ becomes real the two points have the same null coordinate and
$W$ is singular; such a pair is a \emph{return} (red in
Fig.~\ref{fig:returns}), and the first one met lies on the edge of the
tube. That the state is an input separate from the motion is seen in
the Fulling (Rindler) state \cite{Fulling1973}: a uniformly accelerated
detector is not excited in it, although the motion is the same.

\paragraph{The range of the osculating frame.}\phantomsection\label{par:range}
A local description of the Unruh effect, whether it is defined at one
instant or continuously, freezes the acceleration and uses the rest
frame of the osculating hyperbola
\cite{Matsuda2024moving,Matsuda2025qft}, carried forward with the boost
of that instant. When the acceleration changes, this frozen frame
departs from the actual frames $\Lambda(\tau)$ of Sec.~\ref{sec:model},
and the departure grows with the time elapsed since the instant of
freezing. The two-point function correlates the field at two instants
$\tau$ and $\tau'$; between them the acceleration changes by about
$\dot a\,\Delta$, which the frozen frame ignores, so the two-point
function written in that frame inherits an error that grows with
$\Delta$. How large an error is acceptable depends on the gap $E$. For
$E$ large compared with the acceleration, as in
\cite{ObadiaMilgrom2007,FewsterJuarezAubryLouko2016}, the separations
over which the function can be used shrink as $E$ grows; this is the
origin of the scales $E_{\rm ad}$ and $a/(4\pi\,\epsJ^2)$ of
Sec.~\ref{sec:slow}. The thermal form, on the other hand, needs large
separations: the Boltzmann factor comes from the pole of
Eq.~\eqref{eq:Wuniform} at $|\Delta|=2\pi/a$, and the Planck factor from
the poles at its multiples. Only for uniform acceleration is the frozen
frame exact at all separations (Sec.~\ref{sec:model}). The actual
worldline is not an approximation and has no such range; what it limits
is the response itself, through its continuation to complex time.

\paragraph{Range, strip and tube.} The range of the osculating frame,
the strip and the tube are limits of three different kinds. The range belongs to an
approximation and has no definite edge: the faster the acceleration
changes, the shorter it is. Beyond it, a
function written in that frame may be neither integrated nor continued. The strip belongs to the motion; a contour taken past its
edge leaves the contribution of a cut. The tube belongs to the state; a
contour passes its edge, the first return, by leaving a residue. The
strip and the tube are the two entries of the tube-exit rule; the range
is what the frozen-acceleration approximation runs into
(Sec.~\ref{sec:uniformlimit}).

\paragraph{What the data at one instant can tell.}
Can the decay rate be read from the motion at a single instant? Because
$a(\tau)$ is real-analytic, all its derivatives at one instant together
fix the whole trajectory and its continuation into complex time. But
neither $y_{\rm tube}$ nor $h$ is determined exactly by $a(\tau_0)$ and
finitely many of its derivatives at any one time $\tau_0$; for a long
burst such data at the peak give an approximation to $y_{\rm tube}$
(Sec.~\ref{sec:uniformlimit}). Such properties of the continued trajectory still enter
a real-time measurement, through the response, whose decay
rate is set by how far the contours of $\tau$ and $\tau'$ can be
shifted: $d=2\min(y_{\rm tube},h)$.
Section~\ref{sec:uniformlimit} quantifies what is lost by using only
such data at one instant: the frozen-acceleration approximation --- the Planck rate at the
instantaneous acceleration, integrated over time --- fails beyond a gap
$E_{\rm ad}\propto a_0(a_0T)^2$.\footnote{We do not decide whether the
response is thermal in the analytic sense (item~(iii) above). Detailed
balance is sufficient but not necessary for thermal behaviour of a
detector \cite{CarballoRubioEtAl2019}.
 Whether it is \emph{approximately} thermal we
decide numerically, by the criterion of Sec.~\ref{par:criterion}.
 The inverse decay rate, $1/(2\min(y_{\rm tube},h))$, is only the highest
``temperature'' the tail can display, and in the singularity regime the
tail is set by the motion, not by the state.}

\section{Motion and vacuum: the tube-exit rule}\label{sec:theorem}

This section answers the first question of the Introduction, whether
the tail comes from the vacuum or from the motion, by examining the two
inputs together. The decay of the
response is decided by whichever of them fails first when the actual
trajectory is continued into complex proper time: the vacuum, at the
edge of its tube, or the motion, at a singularity of the acceleration.
We first make the two obstructions precise, then state and derive this
as the tube-exit rule, Result~\ref{thm:rule}, and follow the change from
one obstruction to the other.
We treat the $v$-sector with
derivative coupling; the $u$-sector follows by $\eta\to-\eta$.

\subsection{Set-up and assumptions}

\paragraph{Why complex time.}
For $E>0$ the phase $\varphi=E\tau+kv(\tau)$ of the amplitude $B$,
Eq.~\eqref{eq:Brep}, has no real stationary point, since its
derivative $E+k\ee^{\eta}$ is positive. Because the integrand is
analytic, the contour can then be shifted into complex time, where
$\ee^{-\ii E\tau}$ decays; the amplitude is exponentially small in $E$,
and its size is set by the points in complex time that stop the shift.

\paragraph{The intrinsic response.}\phantomsection\label{sec:intrinsic}\phantomsection\label{def:intrinsic}
For a detector coupled at all times, $\chi\equiv1$, the amplitude
\eqref{eq:Brep} becomes
\begin{equation}\label{eq:Finf}
\begin{aligned}
F^{\infty}(E)&\equiv\frac{1}{4\pi}\int_0^\infty k\,|B_\infty(E,k)|^2\,\dd k,\\
B_\infty(E,k)&\equiv\int_{\mathbb R}\ee^{\eta(\tau)}\,\ee^{-\ii(E\tau+kv(\tau))}\,\dd\tau=\int_{\mathbb R}\ee^{-\ii E\tau(v)}\,\ee^{-\ii kv}\,\dd v,
\end{aligned}
\end{equation}
where the integral is an oscillatory integral (the phase has no
stationary point and $\dot\varphi\to E+k\,\ee^{\eta_\pm}>0$ at
$\tau\to\pm\infty$), and $\tau(v)$ is the inverse function of
$v(\tau)$.\footnote{\phantomsection\label{rem:bogoliubov}The amplitude
$B_\infty$ has the form of a Bogoliubov coefficient, but this does not
reduce statement (B) to (A). The second form in~\eqref{eq:Finf} is, up
to normalization, the $\beta$-coefficient between modes of positive
frequency in $\tau(v)$ and inertial modes. In (A) the map
$v\mapsto\tau(v)$ is that of uniform acceleration for all time; in (B)
it is defined by the actual worldline and exists for any motion.}
Integrating by parts gives the absolutely convergent form
\begin{equation}\label{eq:Ainf}
B_\infty(E,k)=-\ii E\int_{\mathbb R}\frac{a\,\ee^{\eta}}{\dot\varphi^{\,2}}\,\ee^{-\ii\varphi}\,\dd\tau .
\end{equation}
It vanishes when $a\equiv0$, so the intrinsic response counts only what
the acceleration generates. It is a total probability, not a rate
(Sec.~\ref{par:windows}).

\paragraph{Assumptions.}
We shift the contour of $B$ down to $\Imag\tau=-y$, where
$|\ee^{-\ii E\tau}|=\ee^{-Ey}$. The following conditions allow
this shift for a realistic motion, a burst of acceleration that dies
away in the past and in the future. They add no physical input to the
motion and the vacuum: (H1) and (H2) say which motions we treat, and
(H3) concerns only the window, a device that is removed at the end.
\begin{enumerate}[label=(H\arabic*)]
\item \emph{Analyticity of the rapidity.} $\eta$ is holomorphic on
      the open strip $S_h=\{-h<\Imag\tau<0\}$ and continuous on its
      closure minus a discrete set; $\ee^{\eta}$ is bounded on closed
      sub-strips $\bar S_y$, $y<h$. Here $h$ is the depth of the
      nearest complex singularity of $a(\tau)$
      (Sec.~\ref{sec:equation_state}).
\item \emph{Asymptotically inertial.}
      $\eta(s-\ii y)\to\eta_\pm\in\mathbb R$ as $s\to\pm\infty$,
      uniformly for $y$ in compact subsets of $[0,h)$, so that the
      ends of the shifted contour do not contribute.
\item \emph{Analytic window.} $\chi$ is analytic in the whole complex plane and bounded by a Gaussian,
      $|\chi(s-\ii y)|\le C\,\ee^{-(s^2-y^2)/2\sigma^2}$ (e.g.\
      $\chi=\ee^{-\tau^2/2\sigma^2}$), so that it adds no singularity
      of its own. (H3) is stronger than needed, since analyticity and the
      bound in the strip $|\Imag\tau|\le y$ suffice. As
      $\sigma\to\infty$, $F(E;\chi_\sigma)\to F^\infty(E)$
      and $|\chi_\sigma(\tau_*)|^2\to1$: far from the burst the integrand
      of $B$ only oscillates, and a wide window adds nothing there. The
      results below therefore hold for $F^\infty$ with $\chi\equiv1$ and
      every factor $|\chi|^2$ replaced by $1$, provided $a(s-\ii y)$ is
      integrable over $s$, as in all our examples.%
      \phantomsection\label{prop:window}\phantomsection\label{cor:windowfree}
\end{enumerate}

\begin{figure}[t]
\centering
\includegraphics[width=\textwidth]{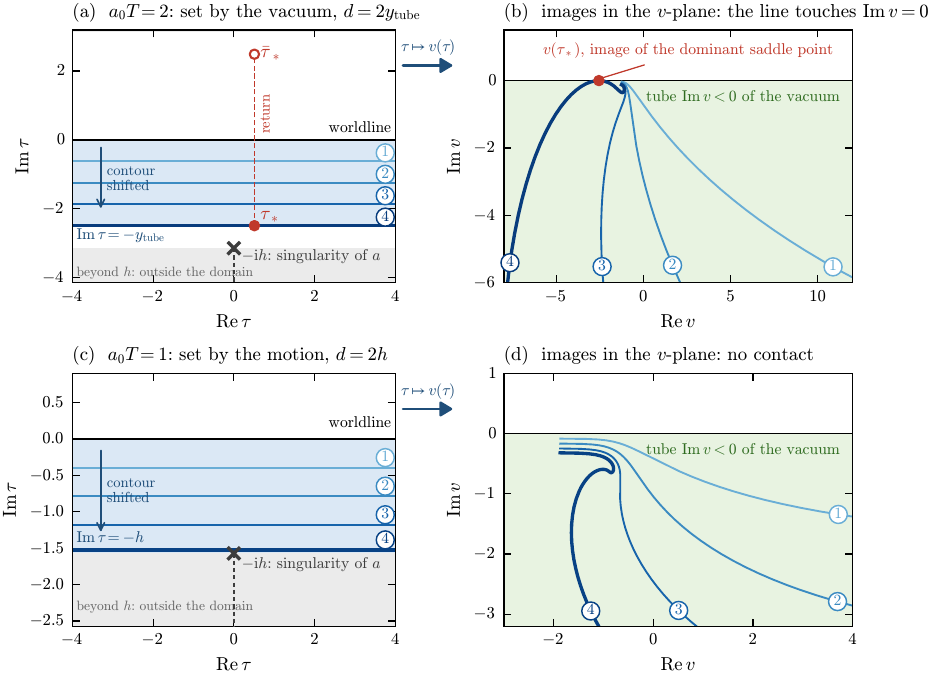}
\caption{How the rule~\eqref{eq:rule} is read off. Shift the contour to the line $\Imag\tau=-y$ in the complex $\tau$-plane (left) and follow its image under the complexified null coordinate $v$ (right). If the image first touches the edge $\Imag v=0$ of the tube (green), the vacuum limits the decay rate, $d=2y_{\rm tube}$ (a,\,b); if the line first reaches the singularity of the acceleration at $-\ii h$, the motion does, $d=2h$ (c,\,d). Profile $a=a_0\sech(\tau/T)$. (a,\,b)~$a_0T=2$: the image of $y=y_{\rm tube}$ touches $\Imag v=0$ at $v(\tau_*)$; the dominant saddle point $\tau_*$ and its mirror image $\bar\tau_*$ form a return, $v(\tau_*)=v(\bar\tau_*)$. (c,\,d)~$a_0T=1$: the images stay inside the tube down to the singularity (lines shown up to $y=0.97h$).}
\label{fig:geometry}
\end{figure}

\paragraph{Tube-exit depth.}\phantomsection\label{def:tubeexit}
Besides the strip of (H1), which belongs to the motion, the shift is
limited by the state. For $s\in\mathbb R$
and $0\le y<h$ define, with
$v(s)=\int_0^s\ee^{\eta}$ real,
\begin{equation}\label{eq:imv}
\Imag v(s-\ii y)=-\int_0^y\Real\,\ee^{\eta(s-\ii y')}\, \dd y',\qquad
 M(y)=\sup_{s\in\mathbb R}\Imag v(s-\ii y).
\end{equation}
In $|B|^2$ the contour of $\tau$ is shifted down to $\tau=s-\ii y$ and
that of $\tau'$ up to $\tau'=s'+\ii y$, and since $v$ is real on the real axis,
$\Imag\big(v(s-\ii y)-v(s'+\ii y)\big)=\Imag v(s-\ii y)+\Imag v(s'-\ii y)$.
Every pair therefore stays in the tube $\Imag(v-v')<0$ of the vacuum
exactly when $M(y)<0$; equivalently, $\ee^{-\ii kv}$ decreases with
$k$ everywhere on the shifted contour. The tube-exit depth is the depth at which the image of the
shifted contour first touches the edge $\Imag v=0$, which is a return
(Sec.~\ref{par:state}),
\[
y_{\rm tube}=\inf\{y\in(0,h]:M(y)\ge0\}\qquad(y_{\rm tube}=\infty\ \text{if
there is no return above }h).
\]
The shift thus meets two obstructions, the tube at $y_{\rm tube}$ and the
singularity of the motion at $h$, and we call $y_*=\min(y_{\rm tube},h)$
the \emph{first-obstruction depth}.
For small $y$, $\Imag v\approx-y\,\ee^{\eta(s)}<0$, so $y_{\rm tube}>0$.
For uniform acceleration $\Imag v(s-\ii y)=-\ee^{as}\sin(ay)/a$, which
gives $y_{\rm tube}=\pi/a$ (Sec.~\ref{sec:model}).
Figure~\ref{fig:geometry} shows the construction for a finite burst.

\subsection{The tube-exit rule}\label{sec:statements}

\begin{result}[Tube-exit rule]\label{thm:rule}
Assume (H1)--(H3). Under the conditions given for each part, the response decays at large gap as $F(E)\sim E^{n}\,\ee^{-dE}$ with
\begin{equation}\label{eq:rule}
d=2\min\big(y_{\rm tube},h\big).
\end{equation}
\begin{enumerate}[label=(\alph*),ref=\theresult(\alph*)]
\item\label{thm:sharp} \emph{Tube-exit regime} ($y_{\rm tube}<h$):
  $d=2y_{\rm tube}$ and $n=\tfrac12$. The full asymptotic form,
  including the constant, is Eq.~\eqref{eq:sharp}; the conditions are
  stated just before it.
\item\label{thm:singsharp} \emph{Singularity regime} ($h<y_{\rm tube}$):
  $d=2h$ and $n=-2$, for a simple pole of the acceleration as in
  Eq.~\eqref{eq:localmodel}. The full form is Eq.~\eqref{eq:singsharp};
  the conditions are stated just before it.
\end{enumerate}
\end{result}
Without these conditions, the inequality
$d\ge2\min(y_{\rm tube},h)$ still holds under (H1)--(H3) alone.

We first show that the response decays at least as fast as the rule says
(Step~1), and then that it decays no faster, when the tube is met first
(Step~2) and when the singularity is met first (Step~3). The prefactor
of Step~3 depends on the kind of singularity, so we give that step in
Sec.~\ref{sec:singsharp}, after the test profiles.

\paragraph{Step 1: the upper bound.}\phantomsection\label{thm:upper}
Under (H1)--(H3) alone, for every $y<y_*$ there is $C_y$ with
\begin{equation}\label{eq:upper}
F(E)\le C_y\,\ee^{-2yE}\qquad(E>0),
\end{equation}
so that $\liminf_{E\to\infty}\big(-\ln F(E)/E\big)\ge2y_*$.
To see this, move the contour of $B$ to $\Imag\tau=-y$
(Fig.~\ref{fig:geometry}). There
$|\ee^{-\ii(E\tau+kv)}|=\ee^{-Ey+k\,\Imag v}$, and
$\Imag v\le M(y)<0$, because the line stays inside the tube. Hence
$|B(E,k)|\le N_y\,\ee^{-Ey-k|M(y)|}$ with
$N_y=\int|\chi(s-\ii y)|\,|\ee^{\eta(s-\ii y)}|\,\dd s$; the same shift
serves every $k$, and the integral over $k$ in Eq.~\eqref{eq:Brep} gives
Eq.~\eqref{eq:upper} with $C_y=N_y^2/(16\pi M(y)^2)$.
Up to factors that grow more slowly than any exponential, the detector
cannot be excited more easily than $\ee^{-2y_*E}$.
For uniform acceleration $y_*=\pi/a$, and the bound has the exponent of
the Boltzmann factor $\ee^{-2\pi E/a}$; in general $1/(2y_*)$ is the highest ``temperature'' that the
tail can display.

\paragraph{Step 2: the touching point is a saddle point.}\phantomsection\label{prop:exitpoint}

To show that the bound~\eqref{eq:upper} is attained when the tube is met
first, we look at the point $\tau_*$ where the shifted contour first
touches the edge of the tube. This point, the \emph{dominant saddle
point}, is a saddle point of the phase of $B$, and it has two further
properties used below.
Suppose $y_{\rm tube}<h$ and that the image at depth $y_{\rm tube}$
touches the edge at a real time $s_*$, i.e.\
$\Imag v(s_*-\ii y_{\rm tube})=0=M(y_{\rm tube})$.
 Let $\tau_*=s_*-\ii y_*$. With $k=\kappa E$ the phase of $B$ is
$-\ii E\varphi_\kappa(\tau)$, $\varphi_\kappa(\tau)=\tau+\kappa v(\tau)$;
for each $\kappa$ let $\tau_s(\kappa)$ denote a saddle point,
$\varphi'_\kappa(\tau_s)=0$. Then:
\begin{enumerate}[label=(\arabic*)]
\item $\ee^{\eta(\tau_*)}$ is real and negative.
 Hence $\tau_*$ is a
      saddle point of the phase $\varphi_\kappa(\tau)=\tau+\kappa
      v(\tau)$ for $\kappa_*=-\ee^{-\eta(\tau_*)}>0$.
\item $\Imag v(\tau_*)=0$, so $v(\tau_*)=v(\bar\tau_*)$: the pair
      $(\tau_*,\bar\tau_*)$ is a \emph{return} (Sec.~\ref{par:state})
      with real midpoint $s_*$ 
      and purely imaginary separation $\Delta=\tau_*-\bar\tau_*=-2\ii
      y_*$.
\item
     $\partial_\kappa \Imag\varphi_\kappa
     (\tau_s(\kappa))|_{\kappa_*}=0$, 
     i.e.\ $\kappa_*$ is a critical point of the exponent of
          $|B(E,E\kappa)|^2$. When $\Imag a(\tau_*)>0$ it is a maximum
          (Eq.~\eqref{eq:gpp} below), and the $k$-integral in
          Eq.~\eqref{eq:Brep} is dominated by $k\simeq\kappa_*E$.
\end{enumerate}
Item (1) holds because the image touches the edge from inside. Along the
line $\Imag v$ is largest at $s_*$, so $\Imag\ee^{\eta(\tau_*)}=0$; and
it reaches zero from below as the depth grows, so
$\Real\ee^{\eta(\tau_*)}<0$. Item (2) holds because $v$ is real on the
real axis, so $v(\bar\tau)=\overline{v(\tau)}$. Item (3) follows from
(2), since at a saddle point the derivative of
$\varphi_\kappa(\tau_s(\kappa))$ with respect to $\kappa$ is
$v(\tau_s)$.

Item (1) has a simple reading: $\ee^{\eta(\tau_*)}<0$ means
$\Imag\eta(\tau_*)=-\pi$ modulo $2\pi$, and in all our examples it is
exactly $-\pi$: the complexified rapidity has turned by half a turn, so
that the image of the shifted contour runs backwards in $v$ (the hook
in Fig.~\ref{fig:geometry}(b)).
For uniform
acceleration $\Imag\eta=-ay$, which gives $y=\pi/a$; the local guess
$\pi/a(s)$ of Fig.~\ref{fig:returns}(b) is this condition with $\eta$
linearized at $s$, which is why it misses the actual depth.

\begin{figure}[t]
\centering
\includegraphics[width=\textwidth]{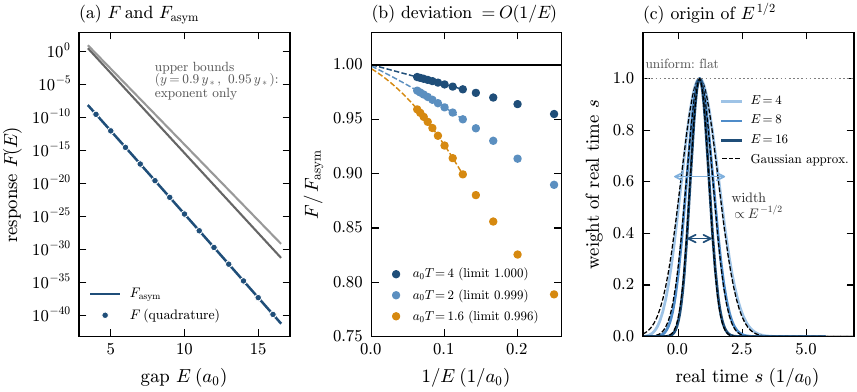}
\caption{The asymptotic form $F_{\rm asym}$, Eq.~\eqref{eq:sharp}, tested
against the response $F$; $a=a_0\sech(\tau/T)$, Gaussian window
$\sigma=6/a_0$ for both.
(a)~$F$ computed by two-dimensional quadrature (points) and $F_{\rm asym}$
(line, no fitted parameter), $a_0T=4$, over thirty decades. Grey: the
upper bounds~\eqref{eq:upper}, which fix only the exponent.
(b)~The ratio $F/F_{\rm asym}$ tends to $1$ as $1/E\to0$ (dashed:
extrapolations, limits in the legend); the deviation grows towards the
vacuum--motion crossover.
(c)~Why the power is $E^{1/2}$: the weight of each real time $s$ in
Eq.~\eqref{eq:sharp_s} narrows about $s_*$ as $E^{-1/2}$. For uniform
acceleration it is flat.}
\label{fig:sharp}
\end{figure}

\paragraph{Step 2, continued: the response with its constant.}
Carrying out the two integrals of Step 2 gives the response with its
constant: the exponent is that of the bound, $2y_*$, and the Gaussian
integrals in $\tau$ about $\tau_*$ and in $\kappa$ about $\kappa_*$
supply the prefactor.
Let $y_{\rm tube}<h$ and let the image touch the edge at $s_*$, as
 above, so that (1)--(3) hold. Assume in addition that it touches the
 edge only there, that $\Imag a(\tau_*)>0$, and that $\chi(\tau_*)\neq0$.
 These conditions exclude coincidences, not kinds of motion. Below each
 real time $s$, the edge of the tube lies at a depth $y_1(s)$, drawn in
 red in Fig.~\ref{fig:returns}(b); it is shallowest at $s_*$, where
 $y_1=y_{\rm tube}$. The second condition says that the edge is curved there
 (Eq.~\eqref{eq:curv} below); for uniform acceleration it is flat. The
 third holds for a Gaussian window. For the test profiles of
 Sec.~\ref{sec:testprofiles} we checked them on a grid at ten durations
 in the tube-exit regime. If one of
 them fails, the bound $d\ge2y_*$ still holds, but Eq.~\eqref{eq:sharp}
 does not apply.
 When all three hold, as $E\to\infty$,
\begin{equation}\label{eq:sharp}
F(E)=|\chi(\tau_*)|^2\;\frac E2\,\ee^{-2y_*E}\;
\sqrt{\frac{\pi}{E\,\Imag a(\tau_*)}}\;\big(1+O(E^{-1})\big).
\end{equation}
We write $F_{\rm asym}$ for the right-hand side of Eq.~\eqref{eq:sharp}.
In particular $d=2y_*$ and the power of the prefactor is $n=\tfrac12$.
Result~\ref{thm:sharp} thus fixes the exponent, the power of $E$ and the
constant, whereas the bound~\eqref{eq:upper} fixes the exponent only
(Fig.~\ref{fig:sharp}(a,b)).

\noindent\emph{Reading Eq.~\eqref{eq:sharp} in real time.}
When the tube is left first, the bound~\eqref{eq:upper} is attained, and
Eq.~\eqref{eq:sharp} can be read as a Boltzmann-like excitation rate
times a duration. To see this, start from uniform acceleration: the
detector is then excited at the constant rate~\eqref{eq:Ghat}, whose
large-gap form is $\tfrac E2\ee^{-2\pi E/a}$, and the response is this
rate times the time. When the acceleration varies, let each real time
$s$ contribute this rate, with $\pi/a$ replaced by the depth $y_1(s)$ of
the edge of the tube below $s$:
\begin{equation}\label{eq:sharp_s}
F(E)\simeq\int\dd s\,|\chi(s)|^2\,\frac E2\,\ee^{-2E\,y_1(s)}.
\end{equation}
This is not a guess: it is the integral over the momentum $k$, rewritten
as an integral over a real time $s$ (see the derivation below).
At large gap the integral is dominated by the shallowest point $s_*$,
where the curvature is
\begin{equation}\label{eq:curv}
y_1''(s_*)=\Imag a(\tau_*),
\end{equation}
as follows by differentiating $\Imag v(s-\ii y_1(s))=0$ twice. Around $s_*$ the integrand is therefore
close to a Gaussian of width $(E\,\Imag a(\tau_*))^{-1/2}$
(Fig.~\ref{fig:sharp}(c)), and the integral returns
Eq.~\eqref{eq:sharp}, with $\chi$ taken at $\tau_*$.

This identifies the two factors of Eq.~\eqref{eq:sharp}. The factor
$\tfrac E2\ee^{-2y_*E}$ is this excitation rate at the shallowest depth
$y_*$. The factor $\sqrt{\pi/(E\,\Imag a(\tau_*))}$ is the width in
$s$ of the weight around $s_*$. Unlike the duration of the burst or of
the window, this width depends on $E$ and shrinks as
$E$ grows. This $E^{-1/2}$, times the $E$ of the excitation rate, gives
$n=\tfrac12$. For uniform acceleration $y_1\equiv\pi/a$ is flat, so
there is no such width, only an excitation rate.

\noindent\emph{Derivation of Eq.~\eqref{eq:sharp}.}
The integral over $\tau$ comes first. Each ratio $\kappa=k/E$ has its own
saddle point $\tau_s(\kappa)$, the complex time at which the
Doppler-shifted frequency of the mode cancels the gap,
$1+\kappa\ee^{\eta(\tau_s)}=0$. There $\varphi_\kappa''=-a(\tau_s)$, and
the Gaussian integral gives
\begin{equation}\label{eq:Bkappa}
|B(E,E\kappa)|^2\simeq\frac{2\pi}{E\,|a(\tau_s)|}\,\frac{|\chi(\tau_s)|^2}{\kappa^2}\,\ee^{-2Eg(\kappa)},\qquad
g(\kappa)=-\Imag\varphi_\kappa(\tau_s(\kappa)).
\end{equation}
The saddle points of
different $\kappa$ lie below different real times, so $\kappa$ labels a
real time; this is why the integral over $\kappa$ becomes the integral
over time in Eq.~\eqref{eq:sharp_s}. By item (3) of
Sec.~\ref{prop:exitpoint}, $g$ is stationary at $\kappa_*$, where
$g(\kappa_*)=y_*$. Since $g'(\kappa)=-\Imag v(\tau_s)$ and
$\tau_s'=-1/(\kappa\,a(\tau_s))$, its curvature there is
\begin{equation}\label{eq:gpp}
g''(\kappa_*)=\frac{\Imag a(\tau_*)}{\kappa_*^2|a(\tau_*)|^2}>0 .
\end{equation}
This is the curvature~\eqref{eq:curv} of the edge of the tube, converted
from time to $\kappa$ by $|\tau_s'|^2=1/(\kappa_*^2|a(\tau_*)|^2)$. The
Gaussian integral over $\kappa$ in
$F=\frac{E^2}{4\pi}\int_0^\infty\kappa\,|B(E,E\kappa)|^2\,\dd\kappa$ then
gives
\begin{equation}\label{eq:gppfull}
F(E)\simeq\frac12\sqrt{\frac{\pi E}{g''(\kappa_*)}}\;
\frac{|\chi(\tau_*)|^2}{\kappa_*|a(\tau_*)|}\,\ee^{-2y_*E},
\end{equation}
which is Eq.~\eqref{eq:sharp}, since
$\kappa_*|a(\tau_*)|\sqrt{g''(\kappa_*)}=\sqrt{\Imag a(\tau_*)}$. Values
of $\kappa$ away from $\kappa_*$ do not contribute: for them the contour
can be placed at a slightly different depth, where the integrand is
exponentially smaller.

\paragraph{The uniform limit.}
For uniform acceleration $a$ is real, $g''=0$, and the saddle is
degenerate along the whole line $\Imag\tau=-\pi/a$: the finite
long-window limit is then the excitation rate
$(E/2)/(\ee^{2\pi E/a}-1)$ rather than $F$,
Eq.~\eqref{eq:Funiform}. The condition $\Imag a(\tau_*)>0$ thus measures
non-stationarity; in our examples it grows as the duration shrinks.

\subsection{Test profiles and the vacuum--motion crossover}\label{sec:testprofiles}
We test the above results mainly on
\begin{equation}\label{eq:sech}
a(\tau)=a_0\,\sech(\tau/T),\qquad \eta(\tau)=a_0T\,\gd(\tau/T),\qquad
 \gd(z)=2\arctan\big(\tanh(z/2)\big),
\end{equation}
where $\gd$ is the Gudermann function ($\gd'=\sech$,
 $\gd(\pm\infty)=\pm\pi/2$).
 The observer is inertial in the far past and future and gains the
total rapidity $\pi a_0T$; no horizon is formed, and the complex
singularities of $a(\tau)$ are known in closed form.
 The profile has simple poles at $\tau=\ii\pi T(n+\tfrac12)$, $n\in\mathbb Z$.
Therefore $\eta$ has logarithmic branch points there and $h=\pi T/2$.
The second family is the Lorentzian profile $a=a_0/(1+\tau^2/T^2)$, with
 $\eta=a_0T\arctan(\tau/T)$.
Its rapidity has logarithmic branch points at $\tau=\pm\ii T$, which
 means $h=T$.
The numerical tests switch the detector by a Gaussian window
$\chi=\ee^{-\tau^2/2\sigma^2}$ centred on the peak of the acceleration.
It satisfies (H3) and enters the results only through its value at
the dominant point, $|\chi(\tau_*)|^2$ or $|\chi(\tau_b)|^2$, so the decay rate does not depend on $\sigma$; where
a prefactor is compared, $\sigma$ is given with the figure.

\paragraph{The vacuum--motion crossover.} 
The two obstructions, the tube at depth $y_{\rm tube}$ and the
singularity of the motion at depth $h$, depend differently on the
duration $T$ of the burst.
 The depth $h$ is proportional to $T$, while for a long burst,
$a_0T\gg1$, $y_{\rm tube}$ stays close to $\pi/a_0$.
 A long burst therefore has $y_{\rm tube}<h$; as the burst is
shortened, $h$ falls until it equals $y_{\rm tube}$.
 A rough estimate replaces $y_{\rm tube}$ by $\pi/a_0$: then
$h=\pi/a_0$ when $a_0T=2$ for the $\sech$ profile ($h=\pi T/2$) and
when $a_0T=\pi$ for the Lorentzian ($h=T$).
 Since $y_{\rm tube}<\pi/a_0$ (Fig.~\ref{fig:returns}(b)), $h$ reaches
$y_{\rm tube}$ only for a shorter burst.
 The condition $h=y_{\rm tube}$ means that the image of the edge
$\Imag\tau=-h$ of the strip just touches the edge of the tube, $\sup_s\Imag v(s-\ii h)=0$, an
equation for $a_0T$ that we solve numerically:
\begin{equation}\label{eq:wall}
(a_0T)_{\rm c}\approx1.20\quad(\sech), \qquad (a_0T)_{\rm
 c}\approx2.07\quad(\text{Lorentzian}), 
\end{equation}
which we call \emph{the vacuum--motion crossover}.
 The values show how short a burst must be for the motion to set the
tail, and no extreme burst is needed: for the $\sech$ profile the
crossover is a total rapidity $\pi a_0T\approx3.8$, a maximal Lorentz
factor of about $3.4$ relative to the rest frame at the peak.
 The shape of the burst matters, but only moderately: the two profiles
differ by less than a factor of $2$.
 At the crossover $d$ is continuous, but its slope jumps
(Fig.~\ref{fig:summary}).

\subsection{The singularity regime: asymptotic form with prefactor}
\label{sec:singsharp}

For bursts shorter than the crossover, $h<y_{\rm tube}$ and the
bound~\eqref{eq:upper} gives $d\ge2h$. We show that the bound is
attained and compute the prefactor.

\paragraph{Form near the singularity.}
Unlike the decay rate, the prefactor depends on the kind of singularity,
so here we need an assumption about it. We take the case of both test
profiles: a simple pole of the acceleration with purely imaginary
residue. For other kinds, such as a residue with a real part or a pole
of the rapidity, the bound $d\ge2h$ still holds, but the prefactor is
not computed here.
Near its singularity the acceleration of both test profiles has a
simple pole; the rapidity, its integral, then has a logarithmic branch
point, and $\ee^{\eta}$ behaves as a power of $\tau-\tau_b$.
Let $\tau_b=-\ii h$ be the nearest singularity of $\eta$
below the real axis (after a shift of the origin of $\tau$), and assume that it is a logarithmic branch point,
\begin{equation}\label{eq:localmodel}
a(\tau)\simeq\frac{\ii\mu}{\tau-\tau_b}, \qquad \ee^{\eta(\tau)}\simeq
 A\,\big(-\ii(\tau-\tau_b)\big)^{\ii\mu},\qquad \mu>0, 
\end{equation}
where $-\ii(\tau-\tau_b)>0$ on the vertical segment above $\tau_b$, so
 that $|A|$ is the limit of $|\ee^{\eta}|$ along that segment.
 For the Lorentzian profile $\mu=a_0T/2$ and for the $\sech$
 profile $\mu=a_0T$, and $|A|=1$ in both cases ($\eta$ is purely
 imaginary on  the imaginary axis). In both cases $\mu$ is proportional
 to the total change of rapidity over the burst,
 $\eta(+\infty)-\eta(-\infty)$, which is $2\pi\mu$ for the Lorentzian
 and $\pi\mu$ for the $\sech$ profile.
 With the branch fixed by continuity from that segment, $\ee^{\eta}$
 stays bounded near $\tau_b$, as (H1) requires, and $v$, its integral,
 has a finite limit $v(\tau_b)$.

\paragraph{Step 3: the response with its constant.}
Wrapping the contour around the singularity gives
the response with its constant. Assume (H1)--(H3), $\chi(\tau_b)\neq0$
and three conditions on the line $\Imag\tau=-h$. First, for simplicity, it contains only one
singularity of the acceleration, and there is no other just below it;
this holds for both test profiles.
Second, near it the acceleration has the form~\eqref{eq:localmodel}.
Third, the image of this line under $v$ stays inside the tube without
touching its edge, $\sup_s\Imag v(s-\ii h)<0$, as in
Fig.~\ref{fig:geometry}(d). Equality would be the vacuum--motion
crossover of Sec.~\ref{sec:testprofiles}, so for the test profiles this
condition is $a_0T<(a_0T)_{\rm c}$, Eq.~\eqref{eq:wall}. Under these
conditions, as $E\to\infty$,
\begin{equation}\label{eq:singsharp}
F(E)=\frac{|A|^2\,|\chi(\tau_b)|^2\; \mu\,\sinh(\pi\mu)}{4\,(\Imag
 v(\tau_b))^2}\;\frac{\ee^{-2hE}}{E^{2}}\,\big(1+O(1/E)\big). 
\end{equation}
In particular $d=2h$ and $n=-2$: the bound~\eqref{eq:upper} is
attained, and the power of $E$ differs from the value $n=\tfrac12$ of
the tube-exit regime. The relative correction is of order $1/E$, but
the form is reached only at very large gaps,
$E\gg\ee^{\pi\mu}/|M_h|$ with $M_h=\sup_s\Imag v(s-\ii h)$: about
$23\,a_0$ for the Lorentzian with $a_0T=1$ and several hundred $a_0$
close to the crossover. The reason is that $|\ee^{\eta}|$ grows to
$\ee^{\pi\mu}$ around $\tau_b$, so that the derivation below needs
$k\ll E\,\ee^{-\pi\mu}$, while larger $k$ are suppressed only by the
tube, through $\ee^{-2k|M_h|}$. Since $M_h\to0$ at the vacuum--motion
crossover, this form does not hold uniformly up to it; nor does the
tube-side form~\eqref{eq:sharp}, whose $1/E$ correction grows as
$\tau_*$ approaches the edge of the strip of analyticity.

\noindent\emph{Derivation of Eq.~\eqref{eq:singsharp}.}
The question is the power of $E$. Push the contour of $B(E,k)$, Eq.~\eqref{eq:Brep}, down:
at depth $y$ the factor $\ee^{-\ii E\tau}$ has size $\ee^{-yE}$. The
contour can pass below depth $h$ everywhere except at $\tau_b$, where it
is caught and wraps around a cut running down from $\tau_b$; this gives
$\ee^{-hE}$. Along the cut, at distance $t$ below $\tau_b$, the factor
$\ee^{-\ii E\tau}$ has size $\ee^{-hE}\ee^{-Et}$, so only $t\lesssim1/E$
matters. There $\ee^{\eta}$, the power in Eq.~\eqref{eq:localmodel}, has
an imaginary exponent and so a fixed size, and the other factors barely
change. The integral along the cut therefore has size
$\ee^{-hE}\int_0^\infty\ee^{-Et}\dd t=\ee^{-hE}/E$, up to a factor
independent of $E$:
\begin{equation}\label{eq:Bsing}
|B(E,k)|^2\simeq|A|^2|\chi(\tau_b)|^2\,\frac{4\pi\mu\sinh(\pi\mu)}{E^2}\;\ee^{-2hE}\,\ee^{2k\Imag v(\tau_b)},
\end{equation}
where the constant comes from the jump of $\ee^{\eta}$ across the cut:
on its two sides $-\ii(\tau-\tau_b)=t\,\ee^{\mp\ii\pi}$, so the jump is
$2\sinh(\pi\mu)\,A\,t^{\ii\mu}$, and
$\int_0^\infty\ee^{-Et}t^{\ii\mu}\,\dd t=\Gamma(1+\ii\mu)\,E^{-1-\ii\mu}$
with $|\Gamma(1+\ii\mu)|^2=\pi\mu/\sinh(\pi\mu)$.
The last factor is set by the state: since $\Imag v(\tau_b)<0$, it
limits the modes to $k\lesssim1/|\Imag v(\tau_b)|$, whatever $E$. The
sum over $k$ therefore adds no power of $E$, and
$\frac1{4\pi}\int_0^\infty k\,\ee^{2k\Imag v(\tau_b)}\dd k=1/(16\pi(\Imag v(\tau_b))^2)$
gives Eq.~\eqref{eq:singsharp}, with $n=-2$. In the tube-exit regime,
by contrast, the modes that matter have $k\propto E$, and their sum is
Eq.~\eqref{eq:sharp_s}: the factor $E/2$ times a width $E^{-1/2}$ about
$s_*$ gives $E^{1/2}$.

\noindent\emph{Reading Eq.~\eqref{eq:singsharp}.}
Here the motion sets both the exponent and the power of $E$, and the
state enters only through the constant; in the tube-exit regime the state sets the
exponent. The power $E^{-2}$ is set by the kind of singularity, and
there is no return and no imaginary-time period to give the tail a
thermal reading.

\subsection{Planar motion in $3+1$ dimensions}\label{sec:31}
So far the field was one chiral sector in $1+1$ dimensions. A detector
in $3+1$ dimensions moving in the $(t,x)$ plane sees both null
coordinates at once: the vacuum two-point function is
$W=-1/(4\pi^2\Delta u\,\Delta v)$, so the tube constrains $u$ and $v$
together, and the emitted quantum carries two light-cone momenta $p$
and $q$. Two questions arise: whether the decay rate of Result~\ref{thm:rule} carries over, and whether its asymptotic form
does. The lower bound on the decay rate does, with the tube exit replaced by the first exit of
either sector. The asymptotic form requires handling a second saddle
point, and we state it as a conjecture supported by numerics.

For the non-derivative coupling,
\begin{equation}\label{eq:Brep31}
F(E)=\frac{1}{4\pi^2}\int_0^\infty\!\!\dd p\int_0^\infty\!\!\dd q\,|B(E;p,q)|^2,\qquad B=\int\chi(\tau)\,\ee^{-\ii(E\tau+p\,v(\tau)+q\,u(\tau))}\dd\tau .
\end{equation}
On the line $\Imag\tau=-y$, $|\ee^{-\ii(pv+qu)}|=\ee^{p\Imag v+q\Imag u}$, so the derivation of~\eqref{eq:upper} goes through verbatim and gives\phantomsection\label{thm:upper31}
\begin{equation}\label{eq:bound31}
d\ge2\min\big(y^{(v)}_{\rm tube},\,y^{(u)}_{\rm tube},\,h\big),
\end{equation}
where $y^{(u)}_{\rm tube}$ is defined with $\eta\to-\eta$: the decay rate is at least twice the depth at which the complexified trajectory first leaves the backward light cone or meets a singularity.

\begin{conjecture}[$3+1$ prefactor]\label{prop:31prefactor}
If the $v$-sector exits first, with dominant saddle point $\tau_*$ and $\Imag u(\tau_*)<0$,
\begin{equation}\label{eq:sharp31}
F(E)\simeq\frac{|\chi(\tau_*)|^2}{4\pi\,|a(\tau_*)|\,|\Imag u(\tau_*)|}\sqrt{\frac{\pi}{E\,g''}}\;\ee^{-2y_*E},\qquad n=-\tfrac12,
\end{equation}
with $g''$ as in \eqref{eq:gpp}; if both sectors exit at the same depth, the two contributions add.
\end{conjecture}
\noindent The saddle equation $E+p\,\ee^{\eta}+q\,\ee^{-\eta}=0$ is quadratic in $\ee^{\eta}$; its second root interferes with the chiral exit saddle unless $E\gg q$, which makes the convergence slow. A proof requires a two-saddle version of the derivation of Eq.~\eqref{eq:sharp} and is left open; the support is numerical (Sec.~\ref{sec:verification}).

\subsection{Numerical checks}\label{sec:verification}\phantomsection\label{sec:robust}
Each result is compared with the response computed numerically from
its definition, without any asymptotic approximation. Three methods are
used: the double integral~\eqref{eq:F}, with the contour of
$\tau-\tau'$ shifted below the coincidence singularity; the amplitude
$B(E,k)$ of Eq.~\eqref{eq:Brep} on a line $\Imag\tau=-y$ inside the
strip, which is exact by Cauchy's theorem; and $B(E,k)$ on the real axis
in 80-bit arithmetic, with no analytic continuation, which cancellation
limits to $F\gtrsim10^{-24}$, that is, to $E\le16\,a_0$. Each was first
validated on a case with an analytic answer. The step sizes, the ranges
and, where applicable, the contour depth and the precision were varied;
the resulting uncertainties are below $10^{-3}$ relative, except where
another accuracy is stated. The scripts were written with the help of an
AI assistant, as stated after the acknowledgments, and are available
from the author on request.

Result~\ref{thm:sharp} is confirmed in exponent, power and constant
with no fitted parameter (Fig.~\ref{fig:sharp}); for $a_0T=4$ the
asymptotic form is within $5\%$ of $F$ from $E=4a_0$ on. The prefactor of
Result~\ref{thm:singsharp} is approached more slowly: for the Lorentzian
with $a_0T=1$ the response is $10\%$ above it at $E=80\,a_0$ and $1\%$
above it at $E=960\,a_0$, and extrapolation in $1/E$ confirms it to about
$0.5\%$. Across the vacuum--motion crossover, the real-axis quadrature
reproduces the decay rate $2\min(y_{\rm tube},h)$ to within $1\%$ on the
tube side and brackets $2h$ on the singularity side (red points in
Fig.~\ref{fig:summary}): there a free fit lies slightly above $2h$ and a
fit with the predicted power slightly below, since the power is not yet
reached at these gaps. The rule also holds, to within $0.15\%$ in sixteen
cases and $0.45\%$ at most in the other three, for nineteen further
profiles in the tube-exit regime, among them profiles without any complex
singularity, with poles of other strengths, and with two or three bumps;
three more, in the singularity regime, are
not yet asymptotic at the gaps computed. The $3+1$ prefactor of
Conjecture~\ref{prop:31prefactor} is supported to a few per cent.

\section{Slowly varying acceleration: how a local temperature fails}\label{sec:slow}

This section answers the second question of the Introduction, how far
a description made at one instant can be trusted: it asks
quantitatively how the Unruh temperature fails when it is used locally. For the same motion and the same vacuum we compare
two quantities. The first is the frozen-acceleration approximation
$F_{\rm fr}$, in which the detector responds at each instant as if it
were uniformly accelerated with the acceleration $a$ of that instant; it
assigns to each instant a local temperature, the Unruh temperature
$a/2\pi$. The second is the actual response $F$, which includes the
change of the acceleration. The decay rate of each is read by continuing
a trajectory to complex time, and the decisive difference is which
trajectory is continued. For $F_{\rm fr}$ it is the osculating hyperbola
of each instant, whose first return lies at depth $\pi/a$. For $F$ it is
the actual trajectory, whose shallowest return lies at depth
$y_{\rm tube}$ and gives $d=2y_{\rm tube}$ (Result~\ref{thm:sharp}).

The failure is set by how fast the acceleration changes: by the
dimensionless jerk and by the curvature of the acceleration. 
At the peak of a long burst the jerk vanishes, and the
curvature alone sets the gap $E_{\rm ad}$ beyond which the
approximation fails (Result~\ref{prop:uniformlimit}). 
For slowly varying acceleration both enter, and the jerk gives the first
correction, which separates the two chiral sectors (Result~\ref{res:chiral}).

\subsection{Long acceleration: the curvature at the peak}\label{sec:uniformlimit}

For a long burst the acceleration is nearly uniform near its peak, so
the approximation and the actual response are expected to agree there. At
large gap the peak dominates the approximation, which therefore decays at the
Unruh value $2\pi/a_0$. The actual decay rate $d$ is smaller by
$1/E_{\rm ad}$, a difference that shrinks as the burst lengthens
(Result~\ref{prop:uniformlimit}).

\begin{result}[The gap $E_{\rm ad}$ beyond which the frozen-acceleration approximation fails]\label{prop:uniformlimit}
For acceleration that lasts long compared with $1/a_0$ and has a smooth
maximum $a_0$ at $\tau=0$, the frozen-acceleration approximation $F_{\rm fr}$,
Eq.~\eqref{eq:FLT}, holds for $E\ll E_{\rm ad}$ and fails beyond, where
\[
E_{\rm ad}\approx0.139\,\frac{a_0^4}{|\ddot a(0)|}.
\]
At large gap the response exceeds $F_{\rm fr}$ by the factor
$\ee^{E/E_{\rm ad}}$: its decay rate is $d=2\pi/a_0-1/E_{\rm ad}$
instead of $2\pi/a_0$.
\end{result}

\paragraph{The frozen-acceleration approximation.}
The approximation adds up, over the instants $c$, the Unruh
rate at the acceleration $a(c)$,
\begin{equation}\label{eq:FLT}
F_{\rm fr}(E)=\int\dd c\,\chi(c)^2\,\hat W_v(E)\big|_{a=a(c)},
\end{equation}
with $\hat W_v$ from \eqref{eq:Ghat}. The window is the Gaussian used in
the numerics; it enters $F$ and $F_{\rm fr}$ alike, and $\chi\equiv1$ for
$F^\infty$. Each term is exact for the osculating hyperbola
(Sec.~\ref{sec:model}); the assumption is that the detector, on its
actual worldline, responds at each instant like this hyperbola. The
factor $\ee^{-2\pi E/a}$ is built from separations of order $2\pi/a$, but
the worldline stays close to the hyperbola only over a shorter range
(Sec.~\ref{par:range}).

\begin{figure}[t]
\centering
\includegraphics[width=\textwidth]{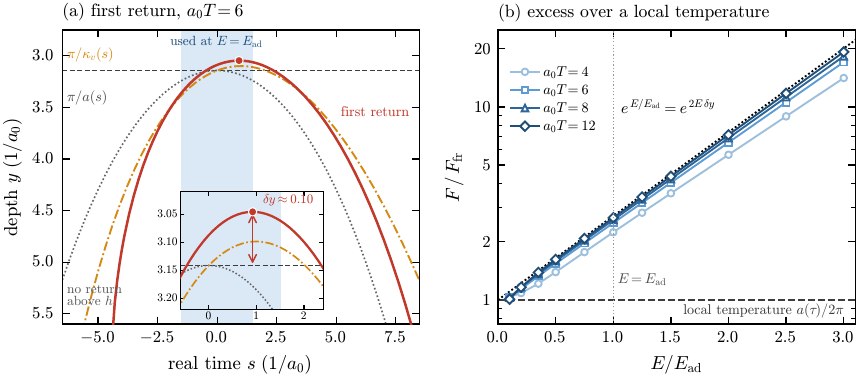}
\caption{How far the local Unruh temperature fails ($\sech$ profile,
$a_0=1$).
(a)~Along real time. The depth $y$ below each instant $s$ sets its weight
$\ee^{-2Ey}$, so a shallower depth means a higher ``temperature''
$1/(2y)$. Grey dotted: the Unruh value $\pi/a(s)$ of each instant,
obtained by continuing the osculating hyperbola beyond its range
(Sec.~\ref{par:range}); dashed: its value $\pi/a_0$ at the peak. Red:
the first return $y_1(s)$ of the actual trajectory, which sets the
response. Near the peak the two nearly coincide, but the red curve is
shallower by $\delta y\approx0.10$ (inset, at $s_*\approx1/a_0$): the
response is slightly ``hotter'' than the Unruh temperature at the peak.
Orange: $\pi/\kappa_v(s)$ of Result~\ref{res:chiral}, which follows
$y_1$ more closely away from the peak. Shaded: the instants that
contribute most to $F_{\rm fr}$ at $E=E_{\rm ad}$; $a_0T=6$.
(b)~Along the gap. The response $F$ divided by the approximation $F_{\rm fr}$,
Eq.~\eqref{eq:FLT}, as in the criterion~\eqref{eq:criterion}. The small
$\delta y$ of (a), multiplied by $2E$, gives the excess
$\ee^{2E\,\delta y}=\ee^{E/E_{\rm ad}}$ (dotted), which grows with the
gap and reaches about twenty at $E=3E_{\rm ad}$. Gaussian window
$\sigma=6T$; numerical uncertainties below $2\%$ at the smallest gaps and
below $10^{-4}$ for $E\ge E_{\rm ad}$.}
\label{fig:localT}
\end{figure}

\paragraph{Why the approximation fails.}
The hyperbola keeps the acceleration $a_0$ of the peak also in complex
time; the actual trajectory does not. Because $\ddot a<0$ at the peak,
the continued acceleration grows with depth,
$a(-\ii y)\simeq a_0+\tfrac12|\ddot a(0)|\,y^2$, and the return is
reached earlier. The shallowest return lies below a time about $1/a_0$
after the peak, at a depth smaller than $\pi/a_0$ by
$\delta y=1/(2E_{\rm ad})$. This is only about $3\%$ of the depth for
$a_0T=6$ (Fig.~\ref{fig:localT}(a)), but the response weighs the depth
with $2E$, through $\ee^{-2yE}$, so it exceeds $F_{\rm fr}$ by
$\ee^{2E\,\delta y}=\ee^{E/E_{\rm ad}}$ (Fig.~\ref{fig:localT}(b)).

The deviation is visible before the asymptotic regime: in the exact
numerics for $a_0T=6$ it is $14\%$ at $E=a_0$ and $54\%$ at
$E=2.5\,a_0$. No choice of instant removes it: $a_0$ is the largest
acceleration, so the depth $\pi/a(c)$ is nowhere smaller than $\pi/a_0$.
Since $E_{\rm ad}$ grows as $(a_0T)^2$, a longer burst extends the range
of the approximation but never removes the failure in the tail.

\paragraph{Criterion for approximate thermality.}\phantomsection\label{par:criterion}
The gap dependence shows where the approximation fails, but it cannot show
that the response is thermal; we therefore define approximate thermality
operationally. We call the response
\emph{approximately thermal to accuracy $\varepsilon$} at gap $E$ if the
response, computed numerically without any local approximation,
agrees with the frozen-acceleration approximation, in which the rate at
each instant is thermal at the local temperature,
\begin{equation}\label{eq:criterion}
\Big|\frac{F(E)}{F_{\rm fr}(E)}-1\Big|\le\varepsilon .
\end{equation}
This is a comparison with $F_{\rm fr}$, not a test of detailed balance,
which a burst does not satisfy exactly (Sec.~\ref{sec:equation_state}).
For long acceleration $F/F_{\rm fr}\simeq\ee^{E/E_{\rm ad}}$
(Fig.~\ref{fig:localT}), so the criterion holds up to
\begin{equation}\label{eq:Eeps}
E_\varepsilon\simeq\ln(1+\varepsilon)\,E_{\rm ad}\approx\varepsilon\,E_{\rm ad}.
\end{equation}
The form $\ee^{E/E_{\rm ad}}$ is the limit of large $a_0T$; at finite
duration the ratio is read from the numerics.

\paragraph{Derivation of Result~\ref{prop:uniformlimit}.} For long
acceleration the exit lies close to the uniform one, at depth $\pi/a_0$
near the peak. What moves it is the first deviation of the rapidity
from linear growth, its cubic term at the peak; to first order in that
term the depth and position of the exit follow from \eqref{eq:imv}.
Set $a_0=1$. Since $\gd(z)=z-z^3/6+O(z^5)$, $\eta(\tau)=\tau-\epsilon\tau^3+O(T^{-4})$ with $\epsilon=1/(6T^2)$, uniformly for $|\tau|=O(1)$. Then $\Real\ee^{\eta(s-\ii y')}=\ee^{s}\big[\cos y'-\epsilon\,\Real\big(\ee^{-\ii y'}(s-\ii y')^3\big)\big]$, and \eqref{eq:imv} gives
\[
\Imag v(s-\ii y)=-\ee^{s}\big[\sin y-\epsilon\,G(s,y)\big],\qquad G(s,y)=\int_0^y\Real\big(\ee^{-\ii y'}(s-\ii y')^3\big)\dd y'.
\]
The first exit occurs near $y=\pi$, at $\sin y=\epsilon\max_sG(s,\pi)$. Expanding $(s-\ii y')^3=s^3-3\ii s^2y'-3sy'^2+\ii y'^3$ and using $\int_0^\pi\cos y\,\dd y=0$, $\int_0^\pi y\sin y\,\dd y=\pi$, $\int_0^\pi y^2\cos y\,\dd y=-2\pi$, $\int_0^\pi y^3\sin y\,\dd y=\pi^3-6\pi$,
\[
G(s,\pi)=-3\pi s^2+6\pi s+\pi^3-6\pi .
\]
The $s^3$ term drops out, so the maximum is finite and attained at $s_*=1$, with $G_{\max}=\pi^3-3\pi$. Hence $y_*=\pi-\epsilon(\pi^3-3\pi)$ and $d=2y_*$. At $\tau_*\to1-\ii\pi$, $\ee^{\eta}\to\ee^{1-\ii\pi}=-\ee$, so $\kappa_*\to1/\ee$; and $a=\sech(\tau/T)\simeq1-\tau^2/2T^2$ with $\tau_*^2=1-\pi^2-2\pi\ii$ gives $\Imag a(\tau_*)\simeq\pi/T^2$. Inserting into \eqref{eq:sharp}, in the form \eqref{eq:gppfull}: $g''\simeq\ee^2\pi/T^2$ and $\frac12\sqrt{\pi E/g''}/(\kappa_*|a_*|)\simeq\frac12\cdot\frac{T\sqrt E}{\ee}\cdot\ee=\frac{T}{2}\sqrt E$.
Restoring $a_0$, for $a=a_0\sech(\tau/T)$ and $a_0T\to\infty$:
\begin{align}
d&=\frac{2\pi}{a_0}\Big[1-\frac{\pi^2-3}{6\,(a_0T)^2}+O\big((a_0T)^{-4}\big)\Big],\label{eq:dT}\\
s_*&\to\frac1{a_0},\qquad \ee^{\eta(\tau_*)}\to-\ee,\qquad \Imag a(\tau_*)\simeq\frac{\pi a_0}{(a_0T)^2},\label{eq:exitT}\\
F(E)&\simeq\frac{T}{2}\sqrt{a_0E}\;|\chi(\tau_*)|^2\,\ee^{-dE}.\label{eq:FT}
\end{align}
The approximation \eqref{eq:FLT} integrates at large $E$ the Planck rate
$\frac E2\ee^{-2\pi E/a(c)}$; with
$2\pi/a(c)\simeq(2\pi/a_0)(1+c^2/2T^2)$ the integral is Gaussian and
gives $F_{\rm fr}\simeq\frac T2\sqrt{a_0E}\,\ee^{-2\pi E/a_0}$. Since
$2\pi/a_0-d=1/E_{\rm ad}$ with
$E_{\rm ad}=\frac{3}{\pi(\pi^2-3)}\,a_0(a_0T)^2\approx0.139\,a_0(a_0T)^2$,
Eq.~\eqref{eq:FT} is $F_{\rm fr}$ multiplied by $\ee^{E/E_{\rm ad}}$
(for a long window, $|\chi(\tau_*)|^2\to1$).

\paragraph{Other profiles.} The derivation uses only the cubic term of $\eta$ near the peak, which for a general profile is $-\tfrac16|\ddot a(0)|\tau^3$. For any long profile $a=a_0f(\tau/T)$ with a smooth maximum, $f(0)=1$, $f'(0)=0$, $f''(0)<0$, the same steps give $d=\frac{2\pi}{a_0}\big[1-\frac{(\pi^2-3)\,|f''(0)|}{6(a_0T)^2}+O((a_0T)^{-4})\big]$ and
\begin{equation}\label{eq:Ead_general}
E_{\rm ad}=\frac{3}{\pi(\pi^2-3)}\,\frac{a_0^4}{|\ddot a(0)|}\approx0.139\,\frac{a_0^4}{|\ddot a(0)|}=0.139\,\frac{a_0(a_0T)^2}{|f''(0)|}.
\end{equation}
The coefficient is therefore profile-dependent through the curvature of the peak: $|f''(0)|=1$ for $\sech$ and $2$ for the Lorentzian, for which $E_{\rm ad}\approx0.070\,a_0(a_0T)^2$.

\subsection{First order in the dimensionless jerk}\label{sec:firstorder}

For slowly varying acceleration, $\epsJ=\dot a/a^2\ll1$, and moderate
gaps, the response follows the frozen-acceleration approximation to leading
order, and the first correction can be given in closed form.
A detector coupled to one chiral sector, as ours is, sees this
correction (Sec.~\ref{sec:model}).

\begin{result}[Chiral temperatures]\label{res:chiral}
When the acceleration changes slowly, the two chiral sectors respond, to
first order in the jerk, as at uniform acceleration with the chiral
rates $\kappa_{v,u}=a\mp\dot a/a$ of Eq.~\eqref{eq:kappa}: while the acceleration is increasing, the $v$-sector is
colder than $a/2\pi$ and the $u$-sector hotter. This holds for gaps $E\ll a/(4\pi\,\epsJ^2)$ and $E\ll a^4/(4|\ddot a|)$, and
the effect cancels for a non-chiral coupling.
\end{result}

\paragraph{Result~\ref{res:chiral} in detail: temperatures, chiral coupling, range, detailed balance.}\phantomsection\label{thm:chiral}
\begin{enumerate}[label=(\roman*)]
\item \emph{Temperatures.} At uniform acceleration the response is Planckian at $a/2\pi$ because $v-v_b$ grows as $\ee^{a\tau}$ (Sec.~\ref{cor:kappa}); for slowly varying acceleration the chiral rates take the place of $a$, and a chiral detector with a slowly varying window sees an approximately Planckian response at the temperatures
\begin{equation}\label{eq:Tvu}
\frac{\kappa_{v,u}}{2\pi}=\frac1{2\pi}\Big(a\mp\frac{\dot a}{a}\Big).
\end{equation}
The $v$-sector is colder when the acceleration grows ($\epsJ>0$). In the picture of the osculating hyperbola, the horizon $v=v_b$ then moves towards the observer (Eq.~\eqref{eq:bdot}), so that $v-v_b$ grows more slowly and $\kappa_v<a$.
\item \emph{Chiral coupling.} The cancellation for a non-chiral coupling can be seen directly: the two-point function $\propto1/(\Delta u\,\Delta v)$ --- in particular for planar motion in $3+1$ dimensions --- gives $\kappa_v\kappa_u/[\sinh(\kappa_v\Delta/2)\sinh(\kappa_u\Delta/2)]$, in which the opposite first-order shifts of $\kappa_v$ and $\kappa_u$ cancel identically; the leading correction is second order.
\item \emph{Range.} The range is set by how far the first pole moves beyond first order in the jerk. The first pole of each sector lies at $\Delta_1=2\pi\ii/\kappa_{v,u}$, which is where the first return of Sec.~\ref{sec:theorem} lies to first order in the jerk, and at large gap the tail comes from $\Delta$ near it and is proportional to $\ee^{-E\,\Imag\Delta_1}$. The first-order form takes the rapidity between the two times, $\eta(c+t)$ for $t$ from $-\Delta/2$ to $\Delta/2$, as $\eta(c)+at+\tfrac12\dot a\,t^2$, that is, the acceleration as changing linearly, and keeps the effect of the jerk on the two-point function only to first order. Near the first pole, $|\Delta|\approx2\pi/a$, two neglected pieces are no longer small: the effect of the jerk at second order, and the cubic term $\tfrac16\ddot a\,t^3$ of the rapidity, which remains at a maximum of $a$, where $\epsJ=0$. They move the pole by a further $\delta\Delta$, Eq.~\eqref{eq:poleshift}. This multiplies the tail by $\ee^{-E\,\Imag\delta\Delta}$, an error that grows with the gap, so the temperatures $\kappa_{v,u}/2\pi$ hold only for $E|\delta\Delta|\ll1$, which gives the two conditions on $E$. At the shallowest return of a long burst, for example, the rate $\kappa_v$ accounts for less than half of the shift $\delta y$ of Sec.~\ref{sec:uniformlimit}; the rest comes from $\ddot a$.
\item \emph{Detailed balance.} Expanding $\Delta v=0$ as for Eq.~\eqref{eq:poleshift}, but at the $n$-th pole, $|\Delta|\approx2\pi n/a$, gives, for both sectors,
\[
\delta\Delta_n=\frac{\ii}{a}\Big[4\pi n\,\epsJ^2+\frac{\pi n(\pi^2n^2-6)}{3}\,\frac{\ddot a}{a^3}\Big],
\]
which reduces to Eq.~\eqref{eq:poleshift} for $n=1$. The expansion is a Taylor series of the rapidity about the midpoint $c$, so it describes the actual motion only for poles well inside its disc of convergence: $\pi n/a$ must be well below the distance $R$ from $c$ to the nearest complex singularity of $a(\tau)$ ($R=h=\pi T/2$ at the peak of the $\sech$ profile, so $n\ll a_0T/2$). Within this range the term in the jerk grows as $n$, like the position of the pole itself, and by itself would keep the poles evenly spaced: to this order it only lowers the temperature $\kappa_{v,u}/2\pi$ by the fraction $2\epsJ^2$. The term in $\ddot a$ grows as $n^3$ and breaks the even spacing: relative to the position of the pole it grows as $n^2$ and becomes of order one as $\pi n/a$ approaches $R$, where the expansion itself fails. The deeper poles thus depart more and more from the evenly spaced poles of the uniform form, and beyond $R$ the expansion says nothing about them. At uniform acceleration it is the whole sequence of evenly spaced poles that makes the response satisfy detailed balance (Sec.~\ref{sec:model}). The temperatures $\kappa_{v,u}/2\pi$, reliable only for the poles well inside $R$, therefore give the Planck form at moderate gaps, where the deeper poles contribute little, but cannot show that the response satisfies detailed balance, which needs the whole sequence.
\end{enumerate}

\paragraph{Derivation: first order in the jerk at fixed midpoint.}\phantomsection\label{sec:exactfirst}\phantomsection\label{prop:exactfirst}
The idea is to compare the two-point function with the uniform form.
If $v$, measured from a horizon, grows exponentially at a fixed rate
$\kappa$, then $\dot v\dot v'/(\Delta v)^2=\kappa^2/[4\sinh^2(\kappa\Delta/2)]$
for any pair of instants; this uniform form is our reference. When the
acceleration changes linearly over the values of $\Delta$ that matter,
the two-point function at a fixed midpoint $c$ agrees with this
reference to first order in the jerk, with $a$ replaced by
$\kappa_{v,u}(c)$.

We treat the two-point function and the response separately, because the
replacement holds for them under different conditions. The two-point
function depends only on the motion between two instants; neither the
gap nor the window enters, and the error is of second order in the jerk.
The response integrates it over all separations with the weight
$\ee^{-\ii E\Delta}$, and the effect of the same error then depends on
the window and grows with the gap. The derivation therefore has three
steps: Step~1 shows the replacement $a\to\kappa_{v,u}$ for the two-point
function, Step~2 carries it over to the response, and Step~3 finds the
range of gaps in which it holds.

\emph{Step 1: the two-point function.} Let
$\eta(c+t)=\eta(c)+gt+\tfrac12\dot g t^2$ (constant jerk, $g=a(c)$).
With $U=\Delta/2$,
\[
\frac{\dot v\dot v'}{(\Delta v)^2}=\frac{g^2}{4\sinh^2gU}\Big[1+2\epsJ\big(gU\coth gU-1\big)\Big]+O(\epsJ^2),
\]
and replacing $g\to g(1-\epsJ)$ in $g^2/(4\sinh^2gU)$ produces the same
factor. As functions of the separation $\Delta$ at fixed midpoint $c$,
therefore,
\begin{equation}\label{eq:exactfirst}
W_{v,u}(c,\Delta)=-\frac{\kappa_{v,u}^2}{16\pi\,\sinh^2(\kappa_{v,u}\Delta/2)}+O(\epsJ^2),\qquad \kappa_{v,u}=a\mp\frac{\dot a}{a}\ \text{ at } c ,
\end{equation}
with a remainder that is $O(\epsJ^2)$ uniformly on bounded separations.

\emph{Step 2: the response.} At each midpoint $c$, replace the exact two-point
function by \eqref{eq:exactfirst} for all separations in the response
integral. The integral over $\Delta$ then gives, at each midpoint $c$,
the uniform-acceleration rate with $a\to\kappa_{v,u}(c)$, and the
response is the integral of these rates over all midpoints: the same
form as Eq.~\eqref{eq:FLT}, with the midpoint as the
instant $c$ and $a(c)$ replaced by $\kappa_{v,u}(c)$. This gives items (i) and (ii)
listed under Result~\ref{res:chiral}; Step~3 gives (iii) and (iv). This form is as
accurate as \eqref{eq:exactfirst} at the values of $\Delta$ that
contribute. On the real axis these are $|\Delta|\lesssim\sigma$, over
which the quadratic term $\tfrac12\dot a\,t^2$ of $\eta$, treated to
first order, must stay small: $\dot a\,\sigma^2\ll1$.

\emph{Step 3: the range of gaps.} Expanding $\Delta v=\int_{-U}^{U}\ee^{\eta(c+t)}\dd t=0$
to second order in $\dot a$ and to first order in the cubic term
$\tfrac16\ddot a\,t^3$ of $\eta$ moves the first pole beyond
$2\pi\ii/\kappa_{v,u}$ by a further
\begin{equation}\label{eq:poleshift}
\delta\Delta=\frac{\ii}{a}\Big[4\pi\,\epsJ^2+\frac{\pi(\pi^2-6)}{3}\,\frac{\ddot a}{a^3}\Big]
\end{equation}
for both sectors, with $\pi(\pi^2-6)/3\approx4.05$; the first term
agrees with the value $\approx13\,\epsJ^2/a$ computed numerically. The condition $E|\delta\Delta|\ll1$ of
(iii) then gives $E\ll a/(4\pi\,\epsJ^2)$ and $E\ll a^4/(4|\ddot a|)$.

\paragraph{Numerical checks.}\phantomsection\label{sec:slownum}
Result~\ref{prop:uniformlimit} is checked against exact tube-exit data
for $a_0T=4$--$32$: the remainder of Eq.~\eqref{eq:dT} scales as
$(a_0T)^{-4}$. Result~\ref{res:chiral} is checked against a direct
computation of the two chiral responses for constant jerk with Gaussian
windows: it reproduces the predicted ratio $(1-\epsJ)/(1+\epsJ)$ of the
chiral rates up to a window effect that is itself predicted by
Eq.~\eqref{eq:exactfirst}.

\subsection{Failure of the local temperature at moderate gaps}\label{sec:relevance}

Do the failure of the local temperature and the vacuum--motion
crossover (Sec.~\ref{sec:testprofiles}) matter only at extreme gaps?
They do not. At a gap
of only two to three times the peak acceleration, the response to a long
burst ($a_0T=6$) already exceeds the frozen-acceleration approximation,
which assigns the local temperature $a/2\pi$ to each instant, by $40$ to
$70$ per cent. For a burst at the crossover, whose maximal
Lorentz factor is only $3.4$, it does so by a factor of about $50$ to
$600$. These are
ratios of small probabilities, not statements about
detectability.\footnote{For
orientation: an acceleration $a_0=10^{20}\,{\rm m\,s^{-2}}$ has
$T_{\rm U}\approx0.4\,{\rm K}$; a gap $E=2a_0$ is then
$\omega\approx6.7\times10^{11}\,{\rm s^{-1}}$, and a burst at the
vacuum--motion crossover lasts $T\approx1.2\,c/a_0\approx4\,$ps. For real
accelerated particles the derivative-coupled chiral model is not the
relevant one.} The kink itself belongs to the limit
$E\to\infty$; at moderate gaps it appears as a rounded bend in the slope
$-\dd\ln F/\dd E$ as a function of the burst duration. These conclusions do not depend on switching: a
burst needs no window (Sec.~\ref{par:windows} and
Appendix~\ref{app:windows}).

\section{Stokes phenomena of the detector amplitude}\label{app:stokes}

This section looks at the response from another angle, through Stokes
phenomena of the detector amplitude, which do not require uniform
acceleration. For uniform acceleration they answer the third question of
the Introduction, where the Planck factor comes from; for a burst they
show how the vacuum and the motion compete.
A Stokes phenomenon is the switching-on of an exponentially small term
in an asymptotic expansion as the variable crosses a Stokes line in its
complex plane \cite{Olver}.
 Familiar examples in physics are the
Landau--Zener transition~\cite{Landau1932, Zener1932, Dykhne1962,
DavisPechukas1976, Berry1990}, and 
particle production in an expanding universe, whose Bogoliubov
coefficients arise as Stokes phenomena \cite{EnomotoMatsuda2021}.
 The Unruh effect contains two Stokes phenomena, one in the time and one
in the energy. For uniform acceleration (Sec.~\ref{sec:stokes_uniform})
the first shows how the excitation amplitude builds up in time and gives
the Boltzmann factor; the second completes it to the Planck factor.

In a burst (Sec.~\ref{sec:stokes_nonuniform}) only the Stokes
phenomenon in time remains, and the tail it gives displays a
``temperature'' that is not the temperature of a state; the motion adds
a contribution of its own. We
show how the contributions of the vacuum and of the motion together
produce the kink of Fig.~\ref{fig:summary}, where the decay rate passes
from one to the other. Section~\ref{sec:stokes_where} compares this
description with the tube argument of Sec.~\ref{sec:theorem}.

\subsection{Uniform acceleration}\label{sec:stokes_uniform}

\begin{figure}[t]
\centering
\includegraphics[width=\textwidth]{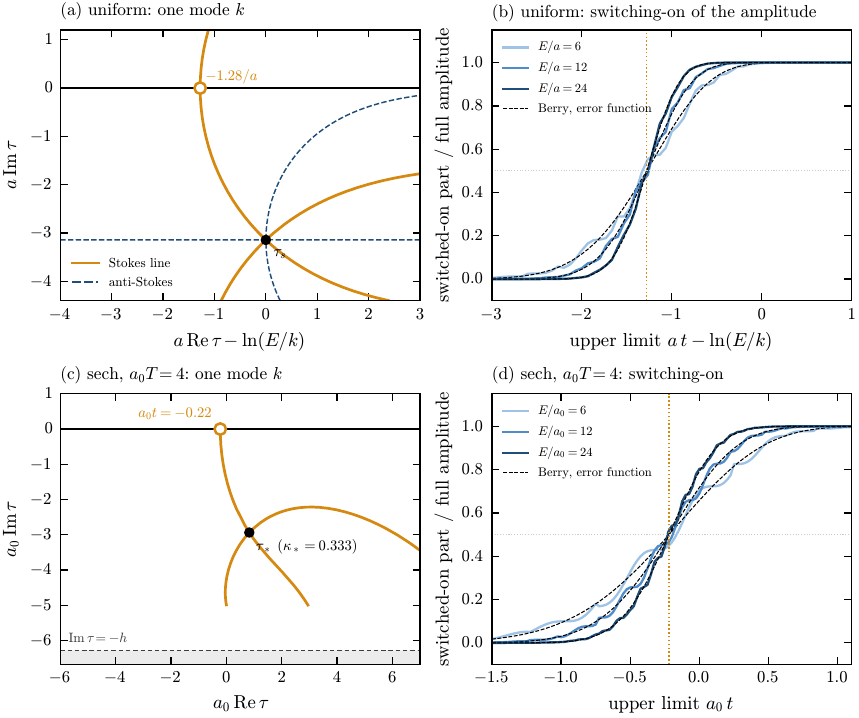}
\caption{The Stokes phenomenon in time for one mode $k$. Top row:
uniform acceleration. Bottom row: a burst, $a=a_0\sech(\tau/T)$ with
$a_0T=4$ (tube regime), for the $k$ that dominates the sum over $k$
($k=\kappa_*E$). Left, the complex $\tau$ plane: the transition point
(black dot; $\tau_s$ of Eq.~\eqref{eq:taus} in (a), $\tau_*$ in (c)) and
its Stokes lines (orange); in (a) also the anti-Stokes lines (dashed).
The amplitude $I_k(t)$, Eq.~\eqref{eq:Ipartial}, is the time integral
up to a time $t$; it is switched on as $t$ crosses the open circle,
where a Stokes line meets the real axis. In (c) the black dashed line
marks $\Imag\tau=-h$, the depth of the singularity of the motion; all
lines are drawn inside the strip $|\Imag\tau|<h$. Right, a numerical
check: $I_k(t)$ minus its end-point series truncated at its smallest
term, divided by $I_k(\infty)$, against $t$, for $E/a=6$, $12$, $24$ in
(b) and $E/a_0=6$, $12$, $24$ in (d). It rises from $0$ to $1$ and
passes through $\tfrac12$, in (d) close to it, where the Stokes line
meets the real axis (vertical dotted line). Dashed: Berry's error
function \cite{Berry1989}, for comparison.}
\label{fig:stokes}
\end{figure}

\paragraph{The Stokes phenomenon in time: origin of the Boltzmann factor.}
To first order in the coupling, the amplitude for the detector to be
excited while one quantum is created in the mode $k$ is, up to a
constant factor and with the coupling switched on in the far past
\cite{UnruhWald1984},
\begin{equation}\label{eq:Ipartial}
I_k(t)=\int_{-\infty}^{t}\dot v(\tau)\,\ee^{-\ii\varphi(\tau)}\,\dd\tau,
\qquad \varphi(\tau)=E\tau+kv(\tau),
\end{equation}
the integrand of $B(E,k)$ in \eqref{eq:Brep} with the window set to $1$
up to the time $t$. For each $k$ this is a two-level problem of the
Landau--Zener kind, with levels $0$ and $E+k\dot v$ that cross only at
complex \emph{transition points} $\tau_s$, the saddle points of the
phase, $\ee^{\eta(\tau_s)}=-1/\kappa$ with $\kappa=k/E$. In the language of exact WKB
\cite{Voros1983,DillingerDelabaerePham1993,KawaiTakei2005,HondaKawaiTakei2015,EnomotoMatsuda2021},
each transition point is where the two simple turning points of the
equivalent second-order equation merge at first order in the coupling:
a double turning point, from which four Stokes lines leave rather than
three (Fig.~\ref{fig:stokes}(a)). For uniform acceleration the nearest one is
\begin{equation}\label{eq:taus}
\tau_s=\frac{\ln(E/k)-\ii\pi}{a}.
\end{equation}
It is not isolated: the transition points
$\tau_n=[\ln(E/k)-(2n+1)\ii\pi]/a$, $n=0,1,\dots$ ($\tau_0=\tau_s$), all lie on one
Stokes line, an infinite degeneracy that the usual analysis of isolated
transition points does not handle. A change of variable removes it (see
\emph{Degenerate transition points} below): the substitution $w=kv(\tau)$ followed by the rotation
$w=-\ii u$ gives exactly
\begin{equation}\label{eq:Iexact}
I_k(t)=\frac1k\Big(\frac ak\Big)^{-\ii E/a}(-\ii)^{s}\,
\gamma(s,\ii kv(t)),\qquad
|I_k(\infty)|^2=\frac1{k^2}\,\frac{2\pi E/a}{\ee^{2\pi E/a}-1},
\end{equation}
with $s=1-\ii E/a$ and $\gamma$ the lower incomplete gamma function.
With the boost-invariant measure $\dd k/k$ the sum over $k$ reproduces
the rate \eqref{eq:Ghat} times the duration. As $t\to\infty$, once the contribution
of the end point is removed, as it is when the coupling is switched off
slowly, $\gamma(s,\ii kv(t))$ becomes the gamma function $\Gamma(s)$, and $|\Gamma(s)|^2$, with the
factor $(-\ii)^s$, gives the Planck factor in \eqref{eq:Iexact}. The Boltzmann factor alone comes from the single
transition point \eqref{eq:taus},
$|\ee^{-\ii\varphi(\tau_s)}|^2=\ee^{-2\pi E/a}$; the rest of the Planck
factor is explained below.

As a function of its upper limit $t$, $I_k(t)$ shows the Stokes
phenomenon of an integral with a saddle point (Fig.~\ref{fig:stokes}, top row). While
$t$ lies before the point where the Stokes line of $\tau_s$ meets the
real axis (open circle in Fig.~\ref{fig:stokes}(a)), $I_k(t)$ is given by the contribution of its end point $t$.
Once $t$ passes that point, the integration path,
deformed into paths of steepest descent, has to run through $\tau_s$
along its Lefschetz thimble, and the exponentially small contribution
of $\tau_s$ is switched on. In $I_k(t)$ this contribution grows from
zero to a constant value as $t$ passes that point
(Fig.~\ref{fig:stokes}(b)), and it is added to the contribution of the
end point. It is what remains as $t\to\infty$, once the latter is
removed, and it gives the Boltzmann factor of the excitation probability
\eqref{eq:Iexact}. The construction uses
only the inertial frame in which the modes are labelled, and it is the
same in any such frame: whichever instant is taken as the origin, the
transition point and its Stokes line are defined in the same way. A
change of $k$ only shifts the time of the build-up, so no instant is
special.

\paragraph{A Stokes phenomenon in the energy: origin of the Planck factor.}
The rest of the Planck factor comes from a second Stokes phenomenon, in
the energy, which appears only when the acceleration is uniform for all
times.
 It lives in the factor $\Gamma(s)$ of the amplitude over all times,
$I_k(\infty)$: as a function of $s$, $\Gamma(s)$ switches on terms
smaller by $\ee^{-2\pi E/a}$, which turn the Boltzmann factor into the
Planck factor.
Since for a burst $I_k(\infty)$ has no such gamma-function
factor, this Stokes phenomenon has no counterpart
(Sec.~\ref{sec:stokes_where}).
 With $x=E/a$ and $z=-\ii x$, Stirling's
series for $\ln\Gamma(z)$ holds without
exponentially small terms for $\Real z>0$; the terms
$-\ln(1-\ee^{\pm2\pi\ii z})$ are switched on across the Stokes lines
$\arg z=\pm\pi/2$ \cite{Berry1991gamma}. Real energies do not cross these
lines but lie on them for every $E$, where a term enters with half its
multiplier. This is exact in the real part:
\begin{equation}\label{eq:stirlingstokes}
\Real\ln\Gamma\Big(1-\frac{\ii E}{a}\Big)
=\underbrace{\tfrac12\ln\frac{2\pi E}{a}-\frac{\pi E}{2a}}_{\text{Stirling}}
\;-\;\tfrac12\ln\big(1-\ee^{-2\pi E/a}\big).
\end{equation}
The Stirling part, with the factor $(-\ii)^s$ of \eqref{eq:Iexact},
gives the Boltzmann factor; in $|\Gamma(s)|^2=\Gamma(1+z)\Gamma(1+\bar z)$ the
two halves of the last term give the Planck denominator
$(1-\ee^{-2\pi E/a})^{-1}$. For the detector, $|I_k(\infty)|^2$ is, up to a
constant factor, the probability of excitation with emission of the quantum $k$.

The same gamma function also appears in statement (A), through the
Bogoliubov coefficients between Minkowski and Rindler modes. In the
wedge $v>0$ a Rindler mode is the power $(av)^{-\ii x}$, and a
Minkowski mode is $\ee^{\mp\ii kv}$. The Bogoliubov
coefficients are therefore, up to normalization,
\begin{equation}\label{eq:mellin}
\int_0^\infty\dd v\,(av)^{-\ii x}\,\ee^{\mp\ii kv}
=a^{-\ii x}\,\Gamma(1-\ii x)\,(\pm\ii k)^{-1+\ii x},
\end{equation}
and the integral with the upper sign coincides with the detector
amplitude over all times, $I_k(\infty)$,
since $\dot v\,\dd\tau=\dd v$.
 This coincidence is a property of uniform
acceleration; it does not
identify (B) with (A) (see the footnote in Sec.~\ref{def:intrinsic}).

\paragraph{Degenerate transition points.}
The substitution $w=kv$ removes the degeneracy of the $\tau_n$, whose
contributions are $\ee^{-2\pi nE/a}$ relative to $\tau_0$: since
$v(\tau+2\pi\ii/a)=v(\tau)$, all $\tau_n$ map to one point on
successive sheets of the logarithm in $(av)^{-\ii x}$, and they
reappear as the exponentially small terms of Stirling's series. The
deeper transition points in time thus reappear as the Stokes phenomenon
of $\Gamma$ in the energy, while the first, $\tau_0$, gives the build-up
in time; the same structure was found for black holes in
Ref.~\cite{LearEtAl2026}. These terms are the copies of the first step
past the deeper returns (Sec.~\ref{sec:model}), which exist only for
uniform acceleration.

\paragraph{Note on an earlier Stokes analysis of the detector.}
The transition point needs the gap. Without it, a mode seen along the
worldline, $\ee^{-\ii\omega t(\tau)}$, is an exact exponential and has
no Stokes phenomenon. Ref.~\cite{Matsuda2024moving} reconstructed the
second-order equation in $\tau$ that has these modes as solutions. Its
leading term $-\omega^2\cosh^2(a\tau)$, used already in
Ref.~\cite{EnomotoMatsuda2022}, has turning points at
$\tau=(2n+1)\ii\pi/2a$ for integer $n$, the nearest at $\pm\ii\pi/2a$.
 The higher-order terms that keep the
solutions exact are singular there and remove the Stokes phenomenon:
the turning points are apparent, as for a singular change of variable
\cite{Koike1999}. Dropping the higher-order terms produced a Stokes
phenomenon, $|\beta|^2\simeq\ee^{-\pi\omega/a}$, that the original
modes do not have; Ref.~\cite{EnomotoMatsuda2022} noted that this
exponent is half the Unruh value. Identified with the detector response, it gave a
factor of $2$ in the exponent and a conclusion about the entanglement
of the Unruh effect. The detector amplitude gives the standard
$\ee^{-2\pi E/a}$ from a single transition point of $E\tau+kv$: there
is no factor of $2$. The correction concerns statement~(B) only.

\subsection{Non-uniform acceleration}\label{sec:stokes_nonuniform}

\begin{figure}[t]
\centering
\includegraphics[width=\textwidth]{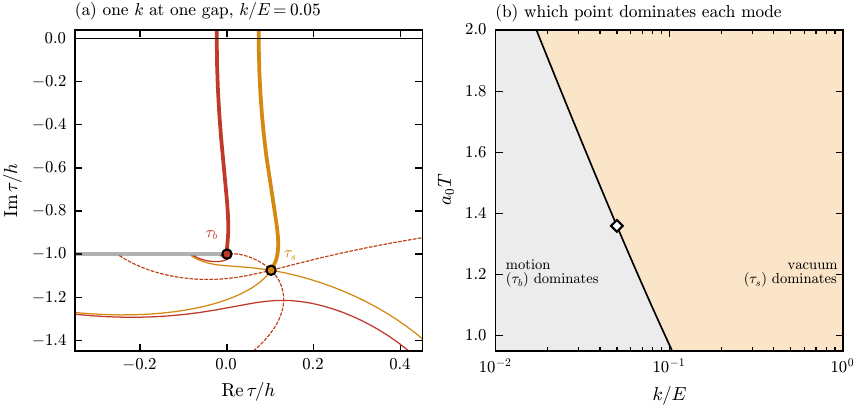}
\caption{The crossover for one $k$, for $a=a_0\,\mathrm{sech}(\tau/T)$, $h=\pi T/2$.
(a)~Stokes lines (solid) of the transition point $\tau_s$ (orange) and
the branch point $\tau_b$ (red) at $k/E=0.05$, $a_0T=1.36$; bold, those
that reach real time; dashed, the lines on which the contributions equal
that of $\tau_b$ (anti-Stokes lines), one of which passes through
$\tau_s$; grey, the cut.
(b)~The point that dominates each mode: the branch point (motion, grey)
or the transition point (vacuum, orange). On the border
$k/E=\kappa_x$ (black line) the two contributions have equal
exponents; diamond: the case of (a).}
\label{fig:crossover}
\end{figure}

Section~\ref{sec:theorem} showed that the decay rate of a burst is set
by the vacuum or by the motion, whichever obstruction is met first, and
the kink of Fig.~\ref{fig:summary} is where the two exchange as the
burst is shortened.
For a burst of fixed duration, however, both contributions are present
in every mode $k$, and which of them dominates depends on $k$.
How do these contributions and the kink appear in the Stokes phenomenon?
We first follow the Stokes phenomenon in time of
Sec.~\ref{sec:stokes_uniform} to a burst (Fig.~\ref{fig:stokes}), then
add the Stokes lines of the motion (Fig.~\ref{fig:crossover}), compare
the two for one $k$, and finally sum over $k$.

\paragraph{One quantum or all of them.}\phantomsection\label{par:onequantum}
For uniform acceleration one need not distinguish a single $k$ from the
sum over $k$: every $k$ gives the same Planck factor. For a burst the
difference is essential. The response always means the sum, while the
Stokes lines below are drawn for one $k$, to show which contribution,
that of the vacuum or that of the motion, is the larger for that $k$.
The two should not be confused.

\paragraph{The Stokes phenomenon in time for a burst.}
A burst has a transition point with Stokes lines as well, and the
amplitude of each $k$ is switched on across the Stokes line that meets
the real axis, as for uniform acceleration (compare Fig.~\ref{fig:stokes}(c,d)
with (a,b)). Figure~\ref{fig:stokes}(c,d) is drawn for one particular
$k$, $\kappa_*=k/E$.

Figure~\ref{fig:stokes}(c) shows no tube, although the tube of
Sec.~\ref{sec:theorem} fixes the decay rate. Bringing in the tube needs
some care, since it belongs to the sum over $k$, not to one $k$. For a
single $k$, $\ee^{-\ii kv}$ is analytic for all complex $v$, so its time
integral can be deformed anywhere in the strip $|\Imag\tau|<h$, where
$v(\tau)$ is analytic; the tube is the region where $\ee^{-\ii kv}$ does
not grow with $k$. The tube therefore enters only through the choice of
$k$. We return to this when we sum over $k$.

\paragraph{The Stokes lines of the motion.}\label{sec:stokes_crossover}
A burst has a second point that uniform acceleration lacks: the branch
point $\tau_b=-\ii h$, where the acceleration is singular. It brings in
the contribution of the motion, as the transition point brings in that
of the vacuum; how the transition point is tied to the tube is seen in
the sum over $k$ below. For each $k$ both are present, and each has one Stokes
line that reaches the real axis (Fig.~\ref{fig:crossover}(a), bold).

\paragraph{Which contribution dominates for one $k$.}
A point at height $\Imag\varphi$ in the plane of the phase
$\varphi=E\tau+kv$ contributes $\ee^{2\Imag\varphi}$, up to a
prefactor, so the higher point gives the larger contribution; for
the duration and the $k/E$ of Fig.~\ref{fig:crossover}(a) the two heights
are equal, and an anti-Stokes line passes through $\tau_s$. The
comparison needs only these heights,
not the rules for switching on a contribution across a Stokes line,
which differ for a transition point and a branch point. Which point is higher depends, apart from
the overall factor $E$, only on $k/E$. The two are equal at a
border value $k/E=\kappa_x$ (Fig.~\ref{fig:crossover}(b)): above it the
transition point is higher and the vacuum dominates; below it the branch
point is higher and the motion dominates. We found this border at every duration we
computed. This crossover belongs to one amplitude
$B(E,k)$, not to the response.

\paragraph{The sum over $k$ and the kink.}
Unlike for uniform acceleration, where the transition point $\tau_s$ of
every $k$ gives the same factor $\ee^{-2\pi E/a}$, the contribution now depends on $k$, so
the response is dominated by the least suppressed $k$: its decay rate is
the smallest exponent over all $k$, each $k$ taking the exponent of the
point that dominates it. At every gap the sum contains quanta on both sides of the border
$k=\kappa_xE$, so we look for the least suppressed $k$ on each side of it.

On the vacuum side the tube enters through the minimum over $k$, as
anticipated above. The transition point of $\kappa=k/E$ contributes
$\ee^{-2Eg(\kappa)}$ with $g(\kappa)=-\Imag\varphi_\kappa(\tau_s(\kappa))$,
and
\begin{equation}\label{eq:gprime}
g'(\kappa)=-\Imag v\big(\tau_s(\kappa)\big).
\end{equation}
The exponent is stationary in $\kappa$ exactly when the transition point
lies on the edge of the tube, that is, when it forms a return with its
mirror image. In the tube regime this is the dominant saddle point
$\tau_*$ at $\kappa_*$ (Fig.~\ref{fig:stokes}(c)), with $g(\kappa_*)=y_{\rm tube}$ and the
rate $2y_{\rm tube}$. The flat $g\equiv\pi/a$ of uniform acceleration is
the degenerate case excluded from Result~\ref{thm:sharp}. On the motion
side the minimum lies at a $k$ independent of the gap, with the rate
$2h$. The smaller of the two is the tube-exit rule~\eqref{eq:rule}, and
the kink is where the two are equal, $y_{\rm tube}=h$; the dashed line
in Fig.~\ref{fig:summary} is the rate of the side that loses. Where the
two rates are close, the prefactors, $E^{1/2}$ and $E^{-2}$, matter as
well, and at finite gap the change is gradual.

If both contributions are present in every mode, what changes at the
kink? The quanta emitted with the excitation.
We computed the spectrum in $k$ of $F^\infty$, that is, how much each $k$
contributes per unit $\ln k$ before the sum is taken, without asymptotics
or Stokes lines. For a long burst ($a_0T=1.5$) it has a
single peak, which moves with the gap and lies at
$k/E=0.205$--$0.206$, against $\kappa_*=0.205$: the quanta of the
vacuum. For a short burst ($a_0T=0.8$) the single peak stays close to, and slightly
above, $k=1/|\Imag v(\tau_b)|$, the scale set by the branch point, whatever the
gap: the quanta of the motion. Just below the crossover ($a_0T=1.1$)
there is one peak at $E=20\,a_0$ and $40\,a_0$, but both are present at
the larger gaps, and the higher one is that of the vacuum at
$E=80\,a_0$ and that of the motion at $160\,a_0$.
The decay rates that meet at the kink are confirmed by integration on
the real axis (Sec.~\ref{sec:verification}). For uniform
acceleration there is no such competition: the branch point moves to
infinity, and the transition points share one Stokes line
(Sec.~\ref{sec:stokes_uniform}).

\subsection{The tube and the Stokes phenomena compared}\label{sec:stokes_where}

Section~\ref{sec:theorem} and this section reach the decay rate
of a burst in two ways. The tube argument works with the sum over $k$
from the start: it moves the time contour into the complex plane until
it meets either the edge of the tube, set by the vacuum, or the
singularity of the motion. The Stokes phenomena work one mode at a
time. At the level of the exponents the two agree: the return in the
tube is the transition point of the dominant $k$, Eq.~\eqref{eq:gprime},
and the singularity of the motion is the branch point $\tau_b$; both
give the tube-exit rule, Result~\ref{thm:rule}.

The tube argument is the more direct. It treats the vacuum and the
motion on the same footing, and it gives the decay rate, with its kink,
as a statement about the response itself.

The Stokes phenomena add three things that the tube does not show.
First, which quanta dominate the response: on either side of the kink,
those that carry the contribution of the vacuum or of the motion
(Sec.~\ref{sec:stokes_nonuniform}). Second, the origin of the Planck factor. In the picture of returns it
is the sum over the deeper returns (Sec.~\ref{sec:model}), which exist
only for uniform acceleration; the Stokes phenomenon in the energy shows
the same terms through the gamma function, and so shows that they need
acceleration that is uniform for all times, but neither a wedge nor a
horizon: the lower limit $v=0$ of
\eqref{eq:mellin} is the horizon in (A) and simply the infinite past for
the detector. The horizon and the Planck factor thus have a common
cause, acceleration that is uniform for all times, and the Planck
factor of the detector should not be regarded as caused by the horizon. Its terms are smaller
than the Boltzmann term by $\ee^{-2\pi E/a}$ and its powers, so they
matter for the Planck form at $E\lesssim a$ and not for the decay
rates. Third, the link to other problems: the transition point is that
of a Landau--Zener problem, and the same gamma function appears in the
Bogoliubov coefficients of (A). This shared gamma function
does not, however, make either Stokes phenomenon a statement about the
thermal state of the field in the wedge, which is entangled with the
second wedge: the detector reads the field
only through the two-point function on its worldline, and its response
is unchanged when a mirror makes the state of the field in the whole
wedge pure \cite{RovelliSmerlak2012}.

Here the Stokes phenomena are compared at the level of the exponents
only, and they need the gap; the kink appears only after the sum over
$k$. The two arguments are thus
complementary: the tube fixes the decay rate of the response; the Stokes
phenomena show each contribution as a point in complex time, whose
amplitude is switched on across its Stokes line, and so show how the
thermal form arises and which quanta dominate it.

\needspace{12\baselineskip}
\section{Summary and discussion}\label{sec:discussion}\label{sec:learned}

An exponential tail in the response of an accelerated detector is not by
itself evidence of the Unruh temperature. A short burst gives such a
tail as well, and there the motion alone sets the decay rate, which has
no relation to $a/2\pi$. Both tails come from the obstruction met
first in complex time, which can come from the vacuum or from the
motion; only the one from the vacuum leads to the Unruh temperature as
the acceleration becomes uniform.

When the acceleration changes, the three questions of the Introduction
have separate answers. The first, whether the tail comes from the vacuum
or from the motion, is answered by the obstruction met first when the
actual trajectory is continued into complex proper time: the edge of the
tube of the vacuum for a long burst, the nearest singularity of the
acceleration for a short one (Result~\ref{thm:rule}); the change from
one to the other is the kink of Fig.~\ref{fig:summary}. As for the second, a temperature assigned to an instant
can be used only below a gap $E_{\rm ad}$, set by how gradually the
acceleration varies (Result~\ref{prop:uniformlimit}); within this range
its first correction differs between the two chiral sectors
(Result~\ref{res:chiral}). As for the third, the Boltzmann factor comes from a
Stokes phenomenon in time. A burst retains it, with Stokes lines from both
the vacuum and the motion, though its tail then displays only a
``temperature'', not the temperature of a state; the rest of the Planck factor comes from a Stokes
phenomenon in energy, which requires acceleration that is uniform for
all times (Sec.~\ref{app:stokes}).

This answers the question asked at the start: why the single scale
$a/2\pi$ plays three roles at once for uniform acceleration, fixing the
decay rate, serving as the temperature assigned to an instant, and
appearing as the temperature in the Planck factor. There the motion supplies no obstruction, so
the vacuum alone sets the decay. The motion coincides with its
osculating hyperbola for all time, so the temperature assigned to an
instant can be used at every gap. And the deeper returns repeat the
first, which gives the Planck factor. Uniform acceleration is the one
case in which all three hold. This is why the Unruh temperature there is
both local and exact. With the elements separated, one also sees what
depends on what: the Planck factor of the detector is not caused by the
horizon; both follow from the same condition, acceleration that is
uniform for all times in the Minkowski vacuum.

Three questions about the flat-spacetime results remain open. The
prefactor in $3+1$ dimensions is a conjecture. No general condition on
$a(\tau)$ is known that guarantees a single dominant saddle point: when
two of them tie, their contributions add in our examples, but two saddle
points of the same mode, as for back-and-forth or oscillatory motion,
would interfere and make the prefactor oscillate in $E$. Finally, we work
to lowest order in the coupling. For uniform acceleration a detector with
small but finite coupling has been proved to approach equilibrium at the
Unruh temperature \cite{DeBievreMerkli2006}, and detector and field have
been treated together beyond first order \cite{LinHu2006}. For a burst,
processes of higher order, such as the emission of two quanta, could
decay more slowly than $\ee^{-dE}$ and would then dominate at large
enough gap.

\subsection{A detector at rest in curved spacetime}\label{sec:open}

In gravitational physics the Unruh effect serves as a guide to how a
state of the field appears to an observer who is not in free fall. Our
results show how far this guide can be followed. The acceleration at one
instant does not by itself fix the response; how the acceleration
changes and the state of the field both enter.

The separation of the elements also applies to a known case in curved
spacetime. By the equivalence principle, a detector held at rest outside
a cold star has the same motion as a detector with the same acceleration
in flat spacetime, yet with the field in its ground state it is not
excited \cite{Boulware1975,ChristensenFulling1977}. Radiation carried by
the state, such as heat or Hawking radiation, plainly lies outside the
equivalence principle, and we set it aside. By radiation we mean what
inertial observers far away measure; that the notion depends on such a
choice is well known \cite{Fulling1973,Unruh1976}. In both cases there is
none.

In $1+1$ dimensions, let $V$ be the null coordinate in which the waves of
one direction have positive frequency in the given state; for the
Minkowski vacuum it is $t+x$. With the metric $\dd s^2=-C\,\dd U\,\dd V$,
\begin{equation}\label{eq:aeff}
a_{\rm eff}\equiv\frac{\dd}{\dd\tau}\ln\dot V=a-\dot V\,\partial_V\ln C .
\end{equation}
The first term is the acceleration, the motion. The second vanishes for
the vacuum of the tangent space at the detector and measures how far the
state departs from it \cite{BarbadoBarceloGaray2012,BarbadoEtAl2016}; in
flat spacetime with the Minkowski vacuum it is zero. Outside a star of
mass $M$, with $f=1-2M/r$, a detector at rest has $a=f'/2\sqrt f$. In the
ground state $V=t+r_*$, with $\dd r_*=\dd r/f$, the second term is $-a$
(Appendix~\ref{app:curved}), and
\begin{equation}\label{eq:starcancel}
a_{\rm eff}=a-a=0 .
\end{equation}
$V$ is then proportional to $\tau$, and the excitation rate is zero. This
is not an accident: in the static states considered here
$a_{\rm eff}\sqrt f$ is the same at every radius, as in Tolman's relation
\cite{Tolman1930}. Far away the detector at rest is inertial and, in the
ground state, is not excited, so $a_{\rm eff}$ vanishes there and
therefore everywhere.

This is consistent with the equivalence principle. The principle fixes
the acceleration, but the acceleration enters the correlation only two
orders below its leading term, as the term $-a^2/12$ that produces the
Unruh effect, and the curvature, which the tangent space leaves out,
enters at the same order (Appendix~\ref{app:curved}). Even without
radiation, the state can therefore depart from the vacuum of the tangent
space; here it does so by exactly the amount that cancels the
acceleration. The departure is set by the curvature accumulated along the
radius, not by its value at the detector. These statements are for a
static star in $1+1$ dimensions. In $3+1$ dimensions the response is also
zero (Appendix~\ref{app:curved}), but whether the elements separate in
the same way, and what happens when the spacetime changes with time,
remain open.

\medskip
\noindent A detector carried along a non-uniform worldline thus measures
neither a temperature of the motion nor one of the state alone, but how
far into complex proper time the relation between the two can be
continued before it meets the first obstruction. In flat spacetime only
the motion can change this relation; in curved spacetime the state of the
field can change it as well, even without radiation, as outside a cold
star.

\acknowledgments
The author is grateful to the staff of the Saitama Institute of Technology for their support.

\paragraph{Conflict of interest and funding.} The author declares no conflict of interest. This work received no specific funding.

\paragraph{Use of AI tools.} During the preparation of this manuscript the author used an AI assistant (Claude Opus 5.5 and 5.6, Anthropic) to draft and revise text, to search the literature, to check derivations, to write the numerical codes and to produce the figures. The numerical results were tested as described in Sec.~\ref{sec:verification}. The author checked every cited work against its original, reviewed and critically assessed all AI-assisted outputs, and takes full responsibility for the content.

\paragraph{Code and data availability.} The numerical codes and their outputs are not publicly available because they are research scripts that have not been prepared for general use. They are available from the author upon reasonable request.

\appendix
\section{Notation}\label{app:notation}

The symbols used in more than one section are collected below; symbols
used only within one derivation are defined there. A subscript $*$
marks quantities at the first obstruction.

\begin{center}\small
\begin{longtable}{>{\raggedright\arraybackslash}p{2.6cm}>{\raggedright\arraybackslash}p{9.2cm}>{\raggedright\arraybackslash}p{2.2cm}}
\toprule
Symbol & Meaning & Where\\
\midrule
\endfirsthead
\toprule
Symbol & Meaning & Where\\
\midrule
\endhead
$\tau$, $s$, $y$ & proper time; on the complexified trajectory $\tau=s-\ii y$ ($s,y$ real, $y\ge0$) & Sec.~\ref{sec:kinematics}\\
$a(\tau)$, $\eta(\tau)$ & proper acceleration and rapidity, $\dot\eta=a$ & Sec.~\ref{sec:kinematics}\\
$u,v$ & inertial null coordinates; $\dot v=\ee^{\eta}$, $\dot u=\ee^{-\eta}$ & Eq.~\eqref{eq:vu}\\
$a_0$, $T$ & peak acceleration and duration of a burst; $a_0T$ is the dimensionless duration & Eq.~\eqref{eq:sech}\\
$\epsJ$, $\epsilon_2$ & dimensionless jerk $\dot a/a^2$; second-order ratio $|\ddot a|/a^3$ & Sec.~\ref{sec:osculating}\\
$b$; $v_b$, $u_b$ & crossing point of the horizons of the osculating hyperbola; its null coordinates & Eq.~\eqref{eq:b}\\
$\kappa_{v,u}$ & chiral rates $a\mp\dot a/a$ & Sec.~\ref{cor:kappa}\\
$a_{\rm eff}$ & effective acceleration in curved spacetime & Eq.~\eqref{eq:aeff}\\
$\chi(\tau)$; $\sigma$ & switching function (window); width of a Gaussian window & Sec.~\ref{par:windows}\\
$E$, $F(E)$ & detector gap; response (excitation probability per coupling$^2$) & Eq.~\eqref{eq:F}\\
$W_v$, $\hat W_v$ & two-point function of one chiral sector along the worldline; its Fourier transform at uniform acceleration & Eqs.~\eqref{eq:Wv}, \eqref{eq:Ghat}\\
$B(E,k)$ & amplitude for excitation with emission of momentum $k$ & Eq.~\eqref{eq:Brep}\\
$\varphi$, $\varphi_\kappa$ & phase of $B$, $\varphi=E\tau+kv(\tau)$; $\varphi_\kappa=\varphi/E$ with $\kappa=k/E$ & Sec.~\ref{sec:theorem}\\
$F^\infty$, $F_{\rm switch}$ & intrinsic response (detector coupled at all times); response of an inertial detector with the same window & Sec.~\ref{def:intrinsic}, App.~\ref{app:windows}\\
$y_{\rm tube}$ & depth at which the line $\Imag\tau=-y$ first leaves the tube $\Imag v<0$ ($\infty$ if no return above $h$) & Sec.~\ref{def:tubeexit}\\
$M(y)$, $M_h$ & largest $\Imag v$ on the line $\Imag\tau=-y$, negative inside the tube; its value at $y=h$ & Eqs.~\eqref{eq:imv}, \eqref{eq:singsharp}\\
$y_1(s)$ & depth of the edge of the tube below the real time $s$; its minimum is $y_{\rm tube}$ & Eq.~\eqref{eq:sharp_s}\\
$h$ & distance from the real axis to the nearest complex singularity of the acceleration & (H1)\\
$y_*$, $\tau_*$, $s_*$ & first-obstruction depth $\min(y_{\rm tube},h)$; dominant saddle point $s_*-\ii y_{\rm tube}$ (tube-exit regime) & Sec.~\ref{prop:exitpoint}\\
$\kappa_*$ & $-\ee^{-\eta(\tau_*)}>0$; the dominant momenta are $k\simeq\kappa_*E$ & Sec.~\ref{prop:exitpoint}\\
$\tau_s(\kappa)$, $g(\kappa)$ & saddle point of $\varphi_\kappa$; $-\Imag\varphi_\kappa(\tau_s)$, the exponent of $|B|^2$ is $-2Eg$ & Sec.~\ref{prop:exitpoint}, Eq.~\eqref{eq:gprime}\\
$d$, $n$ & decay rate (coefficient of $E$ in the exponent; $2\pi/a$ for uniform acceleration) and prefactor power, $F\sim E^n\ee^{-dE}$ & Sec.~\ref{sec:theorem}\\
$\tau_b$, $\mu$ & nearest complex singularity of $a$ and the strength of its pole (residue $\ii\mu$) & Eq.~\eqref{eq:localmodel}\\
$F_{\rm fr}$ & frozen-acceleration approximation to the response & Eq.~\eqref{eq:FLT}\\
$E_{\rm ad}$ & gap beyond which local temperatures fail for long bursts & Result~\ref{prop:uniformlimit}\\
(A), (A$'$), (B), (C) & Bogoliubov, flux, detector and algebraic versions of the Unruh effect & Sec.~\ref{sec:intro}\\
\bottomrule
\end{longtable}
\end{center}

\section{What a window adds}\label{app:windows}

The response of a burst needs no window (Sec.~\ref{par:windows}). When
one is used anyway, it adds transitions of its own. They belong to the
reading of the detector, not to the motion, and can be separated from it.

\paragraph{The switching part.}\phantomsection\label{sec:switchpart}
The switching excites the detector even without acceleration. To
separate this part, expand the two-point function~\eqref{eq:Wv} about
the midpoint of $\tau$ and $\tau'$,
\begin{equation}\label{eq:schwarzian}
\frac{\dot v\dot v'}{(v-v')^2}=\frac1{\Delta^2}+\frac16\{v,\tau\}+O(\Delta^2),
\end{equation}
where $\{v,\tau\}=\dot a-a^2/2$ is the Schwarzian derivative; at fixed
midpoint the left-hand side is even in $\Delta$, so no odd powers occur.
The double pole is the same for every motion. Subtracting the two-point
function of an inertial detector,
$W_0(\Delta)=-1/[4\pi(\Delta-\ii0)^2]$, therefore leaves a smooth
function that is produced by the acceleration alone, and the rest is the
response $F_{\rm switch}$ of an inertial detector with the same window,
which carries no information about the motion. A window that vanishes
outside a finite interval cannot be analytic, so $F_{\rm switch}$ decays
more slowly than any exponential and exceeds the response of the burst
beyond some gap. This gap grows when the whole window is stretched, but
not when only a plateau between ramps of fixed length is lengthened, in
line with what Fewster, Ju\'arez-Aubry and Louko found for uniform
acceleration \cite{FewsterJuarezAubryLouko2016}.

\paragraph{Sharply switched rates.}\phantomsection\label{sec:powerlaw}
A rate at each instant needs the detector to be switched off at that
instant, and this gives a tail that is a power of $E$. Obadia and
Milgrom \cite{ObadiaMilgrom2007} found such a tail for non-stationary
trajectories, and Barbado and Visser \cite{BarbadoVisser2012} attributed
it to the idealized switching. Our results are consistent with this. For
the derivative-coupled chiral detector, the rate with the coupling on in
the infinite past and switched off sharply at $\tau$ is
\begin{equation}\label{eq:Rsharp}
\begin{aligned}
\dot F(E,\tau)&=2\Real\int_{-\infty}^0\dd s\,\ee^{-\ii Es}\big[W_v(\tau+s,\tau)-W_0(s)\big]\\
&=-\frac{\dot S(\tau)}{24\pi E^2}+O(E^{-4}),\qquad S=\{v,\tau\},
\end{aligned}
\end{equation}
where the subtracted inertial term integrates to zero for $E>0$, and the
power law follows by integrating by parts at the switch-off point. It is
the $1+1$ analogue of the tail of \cite{BarbadoVisser2012}. But
$\dot S$ is a total derivative, so the leading tail cancels in
$\int\dot F\,\dd\tau$. Since this integral is $F^\infty(E)$, which decays
exponentially (Result~\ref{thm:rule}), every term of the power series
must cancel. The power law thus belongs to the sharp switch-off, and the
exponential tail to the vacuum and the motion.

\section{Detectors at rest in curved spacetime}\label{app:curved}

This appendix derives Eqs.~\eqref{eq:aeff} and \eqref{eq:starcancel}.
The idea is to compare the frequency of a wave at
the detector with its frequency where it came from; the detector is
excited if their ratio, $\dot V$, changes with $\tau$.

\noindent\emph{The effective acceleration.} In $1+1$ dimensions every
metric can be written locally as $\dd s^2=-C\,\dd U\,\dd V$, and proper time gives
$C\,\dot U\dot V=1$. The only connection coefficients are
$\Gamma^V_{VV}=\partial_V\ln C$ and $\Gamma^U_{UU}=\partial_U\ln C$. The
acceleration vector is $a$ times the unit vector normal to the worldline,
whose components are $(-\dot U,\dot V)$ for an acceleration towards
increasing $V-U$. Hence
\[
\ddot V+\partial_V\ln C\;\dot V^2=a\,\dot V,\qquad
\ddot U+\partial_U\ln C\;\dot U^2=-a\,\dot U .
\]
The first equation is Eq.~\eqref{eq:aeff}. For the waves of the other
direction we choose the sign so that both quantities equal $a$ in flat
spacetime,
\[
a_{\rm eff}^{(U)}\equiv-\frac{\dd}{\dd\tau}\ln\dot U=a+\dot U\,\partial_U\ln C .
\]

\noindent\emph{Cold star.} Let $v=t+r_*$ and $u=t-r_*$, so that
$\dd s^2=-f\,\dd u\,\dd v$. At rest $\dot u=\dot v=1/\sqrt f$. Since
$\partial_v r=f/2$ and $\partial_u r=-f/2$,
\[
\dot v\,\partial_v\ln f=\frac{1}{\sqrt f}\,\frac f2\,\frac{f'}{f}
=\frac{f'}{2\sqrt f}=a,\qquad \dot u\,\partial_u\ln f=-a .
\]
In the ground state $V=v$ and $U=u$, and both effective accelerations
vanish.

\noindent\emph{Static states and radiation.} If $V''(v)/V'(v)=\kappa$ is
constant, as for $V=v$ and $V=\ee^{\kappa v}$, then at rest
$a_{\rm eff}=\dot v\,V''/V'=\kappa/\sqrt f$: the product
$a_{\rm eff}\sqrt f$ is the same at every radius. Far away $f\to1$ and
$a\to0$, the detector at rest is inertial, and by the excitation rate
below it finds the Planck factor at $a_{\rm eff}=\kappa$. Thus $\kappa/2\pi$ is
the temperature of the radiation in these waves as measured by inertial observers far away.
In the ground state $\kappa=0$.

\noindent\emph{The order of the departure.} By Eq.~\eqref{eq:schwarzian},
with $v$ replaced by $V$, the correlation of one direction expands in
$\Delta\tau=\tau-\tau'$ as
\[
-4\pi W=\frac{\dot V(\tau)\dot V(\tau')}{[V(\tau)-V(\tau')]^2}
=\frac{1}{\Delta\tau^2}+\frac16\Bigl(\dot a_{\rm eff}-\frac{a_{\rm eff}^2}{2}\Bigr)
+O(\Delta\tau^2),
\]
with no term in $1/\Delta\tau$. The leading term is the same for every
state; this is what the flatness of spacetime at the detector fixes. The
acceleration, fixed by the equivalence principle, enters only at order
$\Delta\tau^0$, two orders lower: for the vacuum of the tangent space
$a_{\rm eff}=a$, and a constant acceleration gives $-a^2/12$. The
curvature enters at the same order. Write the static metric as
$\dd s^2=-N^2\dd t^2+\dd\ell^2$, with $\ell$ the proper radial distance,
so that $a=N'/N$ and the scalar curvature is $\mathcal R=-2N''/N$ (primes now
denote $\dd/\dd\ell$). Then
\[
\frac{\dd}{\dd\ell}\bigl(a^2N^2\bigr)=-\mathcal R\,N N' .
\]
Since $a_{\rm eff}N$ is constant, the departure
$(a^2-a_{\rm eff}^2)N^2$ obeys the same equation: it is built up by the
curvature along the radius, not fixed by its value at the detector.
Without radiation the departure equals $a^2N^2$; outside the star, where
$N^2=f$ and $\mathcal R=4M/r^3$,
\[
a^2f=\frac12\int_r^\infty\mathcal R\,f'\,\dd r'=\frac{M^2}{r^4}.
\]
The same structure, a local source fixed by the curvature and a constant
fixed by the state, appears in the stress tensor in $1+1$ dimensions
\cite{ChristensenFulling1977}.

\noindent\emph{Excitation rate.} For constant $a_{\rm eff}>0$,
$\dot V\propto\ee^{a_{\rm eff}\tau}$, and with $s=\tau-\tau'$
\[
W=-\frac1{4\pi}\frac{\dot V(\tau)\dot V(\tau')}{[V(\tau)-V(\tau')-\ii\epsilon]^2}
=-\frac{1}{4\pi}\frac{(a_{\rm eff}/2)^2}{\sinh^2[a_{\rm eff}(s-\ii\epsilon)/2]},
\]
and the excitation rate is
\[
\int_{-\infty}^{\infty}\!\dd s\,\ee^{-\ii Es}\,W
=\frac{E}{2}\,\frac{1}{\ee^{2\pi E/a_{\rm eff}}-1}.
\]
For $a_{\rm eff}=0$ the correlation is that of a detector at rest in flat
spacetime, $W=-1/[4\pi(s-\ii\epsilon)^2]$. For $E>0$ the
contour is closed in the lower half-plane, and the only singularity,
$s=\ii\epsilon$, lies above it: the integral is zero. For $a_{\rm eff}>0$
the returns at $s=-2\pi\ii n/a_{\rm eff}$, $n=1,2,\dots$, lie inside and
give the Planck factor. As $a_{\rm eff}\to0$ they move away to infinite
depth and the rate vanishes.

\noindent\emph{$3+1$ dimensions.} The result for the star does not depend
on the reduction to $1+1$ dimensions. In the ground state every mode has
positive frequency with respect to $t$, and for a detector at rest $t$ is
proportional to $\tau$. The correlation then contains only
$\ee^{-\ii\omega s}$ with $\omega\ge0$, whose integral against
$\ee^{-\ii Es}$ vanishes for $E>0$.

\end{document}